\documentclass[%
 aip,
 amsmath,amssymb,
 reprint,%
]{revtex4-1}

\usepackage{graphicx}%
\usepackage{dcolumn}%
\usepackage{bm}%

\usepackage[utf8]{inputenc}
\usepackage[T1]{fontenc}
\usepackage{mathptmx}
\usepackage{etoolbox}

\newcommand{\Vpar}{V_\parallel}
\newcommand{\omc}{\omega_{cj}}
\newcommand{\lyr}{\mathrm{lyr}}
\newcommand{\pphi}{p_\varphi}
\newcommand{\rhoth}[1]{\hat\rho_{\vartheta #1}}

\makeatletter
\def\@email#1#2{%
 \endgroup
 \patchcmd{\titleblock@produce}
  {\frontmatter@RRAPformat}
  {\frontmatter@RRAPformat{\produce@RRAP{*#1\href{mailto:#2}{#2}}}\frontmatter@RRAPformat}
  {}{}
}%
\makeatother
\begin{document}

\title[Generalized Drift-Kinetic Theory of Magnetic Islands with Finite-Width Chaotic Layer]{Generalized Drift-Kinetic Theory of Magnetic Islands with Finite-Width Chaotic Layer}
\author{Vasilii Khavin}
 \email{vkhavin@ucsd.edu}
 \affiliation{Center for Energy Research, University of California San Diego, USA}%
\author{Aleksandra V. Dudkovskaia}%
\affiliation{
York Plasma Institute, University of York, UK%
}%
\author{Dmitri M. Orlov}
 \affiliation{Center for Energy Research, University of California San Diego, USA}%

\date{29 December 2026}

\begin{abstract}
The growth of a neoclassical tearing mode depends on how much of the pressure
gradient survives across the magnetic island. Near the island separatrix,
overlapping secondary island chains can form a layer of chaotic field lines,
where parallel streaming may relax the gradient that an isolated island
sustains. We extend the drift kinetic theory of small magnetic islands in a
low-collisionality tokamak plasma to include such a layer. The layer field is
prescribed as a sum of harmonics localised near the separatrix, and the
equations are expanded in its amplitude. At first order, a phase-weighted
orbit average gives the response of passing electrons along the drift island
contours, with one new term, the detuning from the secondary resonance. In the
limit of small orbit width, the response jumps at each passage through the
resonance by an amount proportional to the displacement of the field line
across the contours. For trapped electrons, this displacement is undone within
each bounce, so to leading order the magnetic drive does not enter the
bounce-averaged response. Ions respond to the layer only through its
electrostatic potential, found from quasineutrality. At second order, the
product of the layer field and the electron response adds one term to the
island equation, which competes with collisions in setting the gradient across
the contours. This gives a closed set of equations for the island, electron
response and potentials. We discuss when the linear response remains valid for
overlapping secondary chains. The numerical solution is left for future work.
\end{abstract}

\maketitle

\section{Introduction}\label{sec:intro}

The growth of a neoclassical tearing mode (NTM) depends on how much of the equilibrium pressure gradient survives across a magnetic island.\cite{carrera,LaHaye2006} Where the pressure profile flattens, the local bootstrap current falls, and the resulting current perturbation can drive further island growth. The extent of flattening depends on the balance between heat transport along and across the magnetic field.\cite{fitzpatrick1995} In DIII-D, as a $2/1$ NTM grew, the electron temperature profile flattened near the O-point and steepened just outside the island.\cite{bardoczi2017} Under what conditions can rapid electron streaming along the field also relax this steep gradient near the separatrix?

For an isolated island, the answer depends on which regions of the plasma a particle can visit along its orbit. When the ion banana width is comparable to the island width, a significant part of the ion bootstrap current survives inside the island.\cite{Poli2002} In the drift kinetic theory of small islands,\cite{imada18,imada19,dud21,dud23a,dud23b} averaging over the fast poloidal motion gives particle trajectories along contours of the drift island stream function $S$. For ions these contours are shifted from the magnetic island by a distance of the order of the orbit width $\rho_{\theta i}$. For passing electrons they coincide with the field-line contours of the island. At low collisionality a passing particle completes many circuits around the island between collisions. The leading distribution at fixed velocity variables is then constant along a contour, but can vary from one contour to the next. Parallel streaming can thus flatten the profile along a contour while preserving a steep gradient across it.

The separatrix is also the part of the island that is most easily destroyed. When secondary island chains overlap near it, they form a layer of chaotic field lines.\cite{rstz1966,chirikov,viana2000} Such lines can be described by the separatrix map, which gives their displacement across the unperturbed contours after each turn around the island.\cite{Abdullaev1995,Abdullaev1996} The primary island can retain a coherent core even as its separatrix breaks up, as seen in gyrokinetic and magnetohydrodynamic simulations.\cite{hornsby2015,wright2022} In experiments the topology of an island also changes in time. In DIII-D, a $2/1$ island with two O-points turned into an island with one as the relative amplitude of the coupled tearing modes changed.\cite{Bardoczi2021} In another DIII-D experiment the transport of heat pulses into a $2/1$ island alternated between two states, and stochasticity was one of the two mechanisms proposed for the stronger transport.\cite{Ida2015} In KSTAR, temperature fluctuations from the region near the X-point spread into the island, and during a minor disruption the island was destroyed as the field lines became stochastic.\cite{Choi2021} Within a chaotic layer a single field line connects regions that lie on different contours of the unperturbed island. The same parallel streaming that equalises the distribution along a contour can now relax the gradient across contours.

How far a chaotic layer relaxes the gradient at the separatrix depends on how heat moves along its field lines. A common approach is to solve the heat diffusion equation with a large parallel conductivity.\cite{Yu2006,Holzl2007,Holzl2008} It has shown that chaos near an island matters for NTMs: once an additional $4/3$ perturbation makes the field around a $3/2$ island ergodic, the bootstrap current perturbation that drives the island becomes smaller.\cite{Holzl2008} This approach, however, sets the heat flux along a line by the local temperature gradient, which is not justified when electrons stream over long distances between collisions.\cite{Yu2006} Such electrons have to be followed along the lines. This was done in the paper by Rechester and Rosenbluth\cite{rr78}, where authors approximate electron trajectories by the magnetic field lines, and in later work that treated the collisional limit\cite{Krommes1983} and a radial electric field.\cite{Harvey1981} The Rechester--Rosenbluth estimate, in turn, applies to electrons that are not trapped and to a field that is stochastic everywhere, and in our problem neither condition is met. Trapped electrons are reflected before they travel far along a line, which is the main reason why the parallel heat transport in a kinetic simulation of the DIII-D edge with resonant magnetic perturbations was much weaker than this estimate.\cite{ParkChang2010} The field is chaotic only in a narrow layer, and outside it the particles still move along the contours of $S$. The layer therefore has to be described together with the island, and separately for passing and trapped electrons.

Another motivation for this paper is that in a chaotic layer transport is not always diffusive. Field-line tracing shows the detailed structure of the layers created by non-axisymmetric perturbations at the edge of diverted tokamaks.\cite{Evans2002,Wingen2009} In one DIII-D discharge the escape of field lines was controlled by partial barriers that belong to nested island chains.\cite{Williams2026} Chaotic dynamics in a reduced model of plasma turbulence has also been described through its recurrent solutions.\cite{Williams2025} We therefore do not replace the layer by a diffusion coefficient. The transport across a contour depends on the displacements that a particle accumulates along its orbit.\cite{rr78,mynick} In the geometry considered here, a passing electron can encounter the same resonance twice in one turn around the island separatrix. Whether the two displacements amplify one another or nearly cancel depends on the phase accumulated between encounters. For this reason we follow the phase of each prescribed harmonic along the unperturbed orbit. This approximation requires a small phase error over one turn and a displacement should be small when compared with the layer width.

In this paper we extend the drift kinetic theory of Ref.~\onlinecite{dud21} to an island with a narrow chaotic layer around its separatrix. We derive a closed set of equations for how the layer changes the local plasma properties. We assume that the layer is formed by overlapping secondary island chains and prescribe its field as a sum of harmonics localised near the separatrix. The equations are expanded in the amplitude of this field. At first order we derive the equations for the response of passing and trapped electrons. The layer acts on the ions only through the electrostatic potential, which is determined by quasineutrality. At second order the product of the layer field and the response, averaged over the orbit, adds one term to the island equation. The numerical solution of these equations is left for future work.

The paper is organised as follows. Section~\ref{sec:theory} introduces the magnetic geometry and the drift kinetic equation, expands it in the amplitude of the layer field and recalls the equation of an isolated island. In Sec.~\ref{sec:response} we derive the response equation in the island variables and average it over the poloidal angle for passing and trapped electrons. Section~\ref{sec:second} gives the layer term in the island equation. In Sec.~\ref{sec:ions} we consider the ions and find the layer potential from quasineutrality. Section~\ref{sec:discussion} contains the discussion, and Sec.~\ref{sec:conclusions} the conclusions. Appendices~\ref{app:drifts} and~\ref{app:island} give the projections of the drifts and the derivation of the isolated-island equation. The scales of the problem are collected in Appendix~\ref{app:scales}. Appendices~\ref{app:checks} and~\ref{app:trapped} contain the derivation of the averaged equations for passing and trapped electrons and the estimates of the omitted terms.

\vspace{0.5em}

\section{Generalized Drift-Kinetic Theory for a Magnetic Island}\label{sec:theory}

\subsection{Magnetic geometry and coordinate system}
The axisymmetric equilibrium magnetic field can be written in a mixed covariant/contravariant form as
\begin{equation}\label{eq:B0}
\mathbf B_0=I(\psi)\nabla\varphi+\nabla\varphi\times\nabla\psi ,
\end{equation}
where $\varphi$ is the toroidal angle, $\psi$ is the poloidal flux, $I=RB_\varphi$ and $R$ is the major radius. An ordered triplet $(\psi,\vartheta,\varphi)$ plays the role of spatial coordinates, where $\vartheta$ is the poloidal angle. The helical angle $\xi=\varphi-q_s\vartheta$, where $q_s=m/n$ is the value of the safety factor $q$ at the rational surface $\psi=\psi_s$. A prime denotes the derivative with respect to $\psi$; the quantity $\vartheta'$ is defined by $\nabla\psi\cdot\nabla\vartheta=\vartheta'R^2B_\vartheta^2$, where $B_\vartheta$ is the poloidal field component. It follows from~\eqref{eq:B0} that $\mathbf B_0\cdot\nabla\vartheta=I/(qR^2)$, so the Jacobian of the coordinates $(\psi,\vartheta,\xi)$ is $qR^2/I$.

For the velocity phase space we use next ordered triplet $(V,\lambda,\sigma)$ , where $V$ is the particle speed $V$, $\lambda$ - pitch-angle variable  and $\sigma=\pm1$ - the sign of the parallel velocity , so that
\begin{equation}\label{eq:Vpar}
V_\parallel=\sigma V\sqrt{1-\lambda B_0},\qquad \omega_{cj}=\frac{eZ_jB_0}{m_j} .
\end{equation}
The index $j$ labels the particle species.

\begin{figure*}
\includegraphics[width=0.47\textwidth]{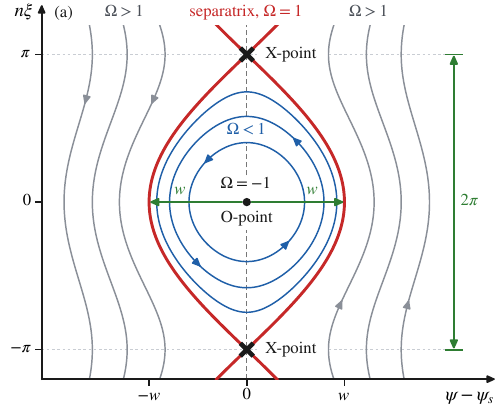}\hfill\includegraphics[width=0.47\textwidth]{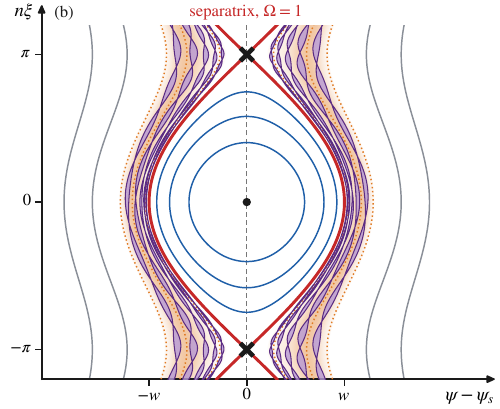}
\caption{\label{fig:island}Main magnetic island and secondary island chains near its separatrix. (a)~Contours of constant $\Omega$, Eq.~\eqref{eq:Omega}: the separatrix (red), the closed contours inside the island (blue) and the open contours outside (grey). The X-points are a distance $2\pi/n$ apart in $\xi$. The arrows show the direction in which $\vartheta$ increases along the field line for $q_s'>0$. (b)~Island chains of the layer~\eqref{eq:layer-field} in a plane $\vartheta=\mathrm{const}$ (schematic). Each chain (violet) belongs to one harmonic and has $\ell_i/n$ islands per period of the main island. The shading is the gaussian envelope $G_i(\Omega)$, the same for all harmonics, and the dotted lines are $\Omega=\Omega_i$ and $\Omega=\Omega_i\pm2\sigma_\Omega$.}
\end{figure*}
\paragraph{Main magnetic island.}To create a single isolated magnetic island, we use the next form of the magnetic field perturbation
\begin{align}\label{eq:island-field}
\mathbf B_1&=\nabla\times\big(A_\parallel\mathbf b_0\big),\notag\\*
A_\parallel&=-\frac{\tilde\psi}{R}\cos n\xi,\qquad
\tilde\psi=\frac{q_s'w^2}{4q_s} ,
\end{align}
where $\mathbf b_0=\mathbf B_0/B_0$ and $w$ is the island half-width in units of $\psi$. To leading order $(qR^2/I)(\mathbf B_1\cdot\nabla\psi)=-nq_s\tilde\psi\sin n\xi$. The field lines of $\mathbf B_0+\mathbf B_1$ lie on surfaces of constant $\Omega$
\begin{equation}\label{eq:Omega}
\Omega=\frac{2(\psi-\psi_s)^2}{w^2}-\cos n\xi ;
\end{equation}
where the island separatrix corresponds to $\Omega=1$ [Fig.~\ref{fig:island}(a)].
\paragraph{Chaotic magnetic layer.}A secondary perturbation is added to the magnetic field,
\begin{equation}
\mathbf B_2\equiv a_L\mathbf b_2=\nabla\times\big(A_{2\parallel}\mathbf b\big) ,\label{eq:B2def}
\end{equation}
where $\mathbf b$ is the unit vector along $\mathbf B_0+\mathbf B_1$ and $a_L$ is a formal small parameter (the layer amplitude). The parallel vector potential is a sum of harmonics,
\begin{align}
A_{2\parallel}&=\sum_iA_i\,G_i(\Omega)\cos\zeta_i,\label{eq:layer-field}\\
\zeta_i&=\ell_i\xi-N_i\vartheta+\alpha_i,\notag\\
G_i(\Omega)&=\exp\Big[-\frac{(\Omega-\Omega_i)^2}{2\sigma_\Omega^2}\Big] .\label{eq:Genv}
\end{align}
Here $G_i(\Omega)$ is an envelope localised near the separatrix in a strip of width $\sigma_\Omega$ in $\Omega$, $\ell_i$ and $N_i$ are new mode numbers, $N_i\neq0$, and the phases $\alpha_i$ are given. In the angles $(\varphi,\vartheta)$ the phase is $\zeta_i=\ell_i\varphi-m_i\vartheta+\alpha_i$ with $m_i=\ell_iq_s+N_i$. A harmonic is resonant on the surface where
\begin{equation}
\ell_i\,(q-q_s)=N_i .\label{eq:resonance}
\end{equation}
Near the rational surface $q-q_s=q_s'(\psi-\psi_s)$, so the resonance lies at $x_i\equiv(\psi-\psi_s)/w=N_i/(\ell_iq_s'w)$. Since layer lies near the separatrix $x_i\sim1$ therefore $\ell_i\sim N_i/(q_s'w)=O(\Delta)\gg1$. Figure~\ref{fig:island}(b) shows the island chains that such harmonics form near the separatrix.
\paragraph{Small parameters.} As in Ref.~\onlinecite{dud21}, we assume
\begin{equation}
\Delta=\frac{w}{r_sRB_\vartheta}\ll1,\qquad
\varepsilon=\frac{r_s}{R_0}\ll1,\qquad
\delta_j\ll1 ,\label{eq:ordering}
\end{equation}
where $r_s$ is the minor radius of the rational surface and $\delta_j$ is the collisionality parameter. In Ref.~\onlinecite{dud21} $\delta_i\equiv\nu_{ii}/(\varepsilon k_\parallel V_{Ti})$ and $\delta_e\equiv\nu_e/(\varepsilon k_\parallel V_{Te})$ with $\nu_e=\nu_{ee}+\nu_{ei}$, where $k_\parallel$ is the parallel wave number at the distance $w$ from the rational surface. The orbit width is characterized by $\hat\rho_{\vartheta j}=IV_{Tj}/\omega_{cj}w$, where $V_{Tj}$ is the thermal velocity. For ions $\hat\rho_{\vartheta i}\sim1$ and for electrons $\hat\rho_{\vartheta e}\ll1$ (see Appendix \ref{app:scales}). To these parameters, we add the layer amplitude and the gaussian envelope width $\sigma_\Omega$.

\providecommand{\texorpdfstring}[2]{#1}
\subsection{Drift kinetic equation in \texorpdfstring{$(\psi,\vartheta,\xi)$}{island coordinates}}\label{sec:dke}

We follow Ref.~\onlinecite{dud21} and write the distribution function of species $j$ as
\begin{equation}
f_j=\Big(1-\frac{eZ_j\Phi}{T_j}\Big)f_j^M+g_j ,\label{eq:fM}
\end{equation}
where $f_j^M$ is the Maxwellian and $\Phi$ is the electrostatic potential. The perturbed part $g_j$ satisfies
\begin{align}
&V_\parallel\nabla_\parallel g_j+\mathbf V_E\cdot\nabla g_j+\mathbf V_b\cdot\nabla g_j\notag\\
&\quad-\frac{eZ_j}{m_jV}\big[V_\parallel\nabla_\parallel\Phi+\mathbf V_b\cdot\nabla\Phi\big]\frac{\partial g_j}{\partial V}=C_j(g_j) .\label{eq:dke}
\end{align}
The velocity derivative is taken at fixed position and magnetic moment $\mu$. Here $C_j$ is the collision operator. Equation~\eqref{eq:dke} omits terms of order $\Delta^2$ in the island ordering.

The parallel derivative $\nabla_\parallel=\mathbf b_t\cdot\nabla$ follows the total field $\mathbf B=\mathbf B_0+\mathbf B_1+\mathbf B_2$, with $\mathbf b_t=\mathbf B/|\mathbf B|$. We evaluate the magnetic and $\mathbf E\times\mathbf B$ drifts using $\mathbf B_0$. Appendix~\ref{app:drifts} gives the projections of all three velocities onto $(\psi,\vartheta,\xi)$.

To express Eq.~\eqref{eq:dke} in these coordinates, we use $\partial_V|_\mu=\partial_V|_\lambda-(2\lambda/V)\partial_\lambda$ and multiply by $qR^2B_0/(I V_\parallel)$. Defining
\begin{align}
h&\equiv\frac{B_0}{|\mathbf B_0+\mathbf B_1+\mathbf B_2|},\notag\\
\mathcal W_j&\equiv\frac{qR^2B_0}{IV_\parallel}\big[V_\parallel\nabla_\parallel\Phi+\mathbf V_b\cdot\nabla\Phi\big] ,\label{eq:hdef}
\end{align}
we obtain the drift kinetic equation in $(\psi,\vartheta,\xi,\lambda,V;\sigma)$,
\begin{align}
&\Big\{h\Big[1+\frac{qR^2}{I}(\mathbf B_1+\mathbf B_2)\cdot\nabla\vartheta\Big]-I\partial_\psi\Big(\frac{V_\parallel}{\omega_{cj}}\Big)\notag\\
&\quad+\frac{I}{V_\parallel B_0}\partial_\psi\Phi+\frac{qR^2\vartheta'B_\vartheta^2}{IV_\parallel B_0}\partial_\xi\Phi\Big\}\partial_\vartheta g_j\notag\\
&+\Big\{h\frac{qR^2}{I}(\mathbf B_1+\mathbf B_2)\cdot\nabla\psi+I\partial_\vartheta\Big(\frac{V_\parallel}{\omega_{cj}}\Big)-\frac{I}{V_\parallel B_0}\partial_\vartheta\Phi\notag\\
&\quad+\frac{qR^2}{IV_\parallel B_0}\Big(B_0^2+\frac{m-nq}{nq}B_\varphi^2\Big)\partial_\xi\Phi\Big\}\partial_\psi g_j\notag\\
&+\Big\{h\Big[q-q_s+\frac{qR^2}{I}(\mathbf B_1+\mathbf B_2)\cdot\nabla\xi\Big]\notag\\
&\quad+\frac{qR^2}{I}\Big(B_0^2+\frac{m-nq}{nq}B_\varphi^2\Big)\partial_\psi\Big(\frac{V_\parallel}{\omega_{cj}}\Big)\notag\\
&\quad+\frac{qR^2}{I}\vartheta'B_\vartheta^2\partial_\vartheta\Big(\frac{V_\parallel}{\omega_{cj}}\Big)\notag\\
&\quad-\frac{qR^2}{IV_\parallel B_0}\vartheta'B_\vartheta^2\partial_\vartheta\Phi\notag\\
&\quad-\frac{qR^2}{IV_\parallel B_0}\Big(B_0^2+\frac{m-nq}{nq}B_\varphi^2\Big)\partial_\psi\Phi\Big\}\partial_\xi g_j\notag\\
&-\frac{eZ_j}{m_jV}\mathcal W_j\Big(\partial_Vg_j-\frac{2\lambda}{V}\partial_\lambda g_j\Big)
=\frac{qR^2B_0}{IV_\parallel}C_j(g_j) ,\label{eq:full}
\end{align}
where
\begin{align}
\mathcal W_j={}&\Big\{h\Big[1+\frac{qR^2}{I}(\mathbf B_1+\mathbf B_2)\cdot\nabla\vartheta\Big]-I\partial_\psi\Big(\frac{V_\parallel}{\omega_{cj}}\Big)\Big\}\partial_\vartheta\Phi\notag\\
&+\Big\{h\frac{qR^2}{I}(\mathbf B_1+\mathbf B_2)\cdot\nabla\psi+I\partial_\vartheta\Big(\frac{V_\parallel}{\omega_{cj}}\Big)\Big\}\partial_\psi\Phi\notag\\
&+\Big\{h\Big[q-q_s+\frac{qR^2}{I}(\mathbf B_1+\mathbf B_2)\cdot\nabla\xi\Big]\notag\\
&\quad+\frac{qR^2}{I}\Big(B_0^2+\frac{m-nq}{nq}B_\varphi^2\Big)\partial_\psi\Big(\frac{V_\parallel}{\omega_{cj}}\Big)\notag\\
&\quad+\frac{qR^2}{I}\vartheta'B_\vartheta^2\partial_\vartheta\Big(\frac{V_\parallel}{\omega_{cj}}\Big)\Big\}\partial_\xi\Phi .\label{eq:Wfull}
\end{align}
In the expression above we used $R^2B_\varphi^2=I^2$.

\subsection{Expansion in the layer amplitude}\label{sec:first}
We can expand the magnetic field, the distribution function and the potential in $a_L$:
\begin{align}
\mathbf B&=\mathbf B_0+\mathbf B_1+a_L\mathbf b_2\notag\\
g_j&=g_{j,0}+a_Lg_{j,1}+a_L^2g_{j,2}\notag\\
\Phi&=\Phi_0+a_L\Phi_1+a_L^2\Phi_2 .\label{eq:amp-exp}
\end{align}
The layer field enters~\eqref{eq:full} linearly through the three projections of $\mathbf B_2=a_L\mathbf b_2$ and nonlinearly through the factor $h$. Expanding $|\mathbf B_0+\mathbf B_1+a_L\mathbf b_2|^{-1}$ in powers of $a_L$ gives
\begin{align}
h&=h_0+a_Lh_1+a_L^2h_2+\dots,\notag\\
h_0&=\frac{B_0}{|\mathbf B_0+\mathbf B_1|},\qquad
h_1=-h_0\,\frac{\mathbf b\cdot\mathbf b_2}{|\mathbf B_0+\mathbf B_1|},\notag\\
h_2&=h_0\,\frac{3(\mathbf b\cdot\mathbf b_2)^2-|\mathbf b_2|^2}{2|\mathbf B_0+\mathbf B_1|^2} .\label{eq:h01}
\end{align}
Accordingly, $\mathcal W_j=\mathcal W_{j,0}+a_L\mathcal W_{j,1}+\dots$, where $\mathcal W_{j,0}$ is expression~\eqref{eq:Wfull} with $h\to h_0$, $\mathbf B_2\to0$, $\Phi\to\Phi_0$,
\begin{align}
\mathcal W_{j,0}={}&\Big\{h_0\Big[1+\frac{qR^2}{I}(\mathbf B_1\cdot\nabla\vartheta)\Big]-I\partial_\psi\Big(\frac{V_\parallel}{\omega_{cj}}\Big)\Big\}\partial_\vartheta\Phi_0\notag\\
&+\Big\{h_0\frac{qR^2}{I}(\mathbf B_1\cdot\nabla\psi)+I\partial_\vartheta\Big(\frac{V_\parallel}{\omega_{cj}}\Big)\Big\}\partial_\psi\Phi_0\notag\\
&+\Big\{h_0\Big[q-q_s+\frac{qR^2}{I}(\mathbf B_1\cdot\nabla\xi)\Big]\notag\\
&\quad+\frac{qR^2}{I}\Big(B_0^2+\frac{m-nq}{nq}B_\varphi^2\Big)\partial_\psi\Big(\frac{V_\parallel}{\omega_{cj}}\Big)\notag\\
&\quad+\frac{qR^2}{I}\vartheta'B_\vartheta^2\partial_\vartheta\Big(\frac{V_\parallel}{\omega_{cj}}\Big)\Big\}\partial_\xi\Phi_0 .\label{eq:W0}
\end{align}
Substituting the series into~\eqref{eq:full} and collecting powers of $a_L$ gives three equations. This is the island equation from Refs.~\onlinecite{dud21,dud23b}.
\paragraph{Zeroth order.} The coefficient of $a_L^0$ is Eq.~\eqref{eq:full} with $h\to h_0$, $\mathbf B_2\to0$, $\Phi\to\Phi_0$, $\mathcal W_j\to\mathcal W_{j,0}$ and $g_j\to g_{j,0}$. This is the island equation without the layer. We assume that the solution to this equation is given by means of the RDK-NTM code developed in Refs.~\onlinecite{dud21,dud23b}.
\paragraph{First order.} The terms proportional to $a_L^1$ consists of three groups. The first group is the island operator acting on the response $g_{j,1}$ associated with the layer perturbation:
\begin{align}
&\Big\{h_0\Big[1+\frac{qR^2}{I}(\mathbf B_1\cdot\nabla\vartheta)\Big]-I\partial_\psi\Big(\frac{V_\parallel}{\omega_{cj}}\Big)\notag\\
&\quad+\frac{I}{V_\parallel B_0}\partial_\psi\Phi_0+\frac{qR^2\vartheta'B_\vartheta^2}{IV_\parallel B_0}\partial_\xi\Phi_0\Big\}\partial_\vartheta g_{j,1}\notag\\
&+\Big\{h_0\frac{qR^2}{I}(\mathbf B_1\cdot\nabla\psi)+I\partial_\vartheta\Big(\frac{V_\parallel}{\omega_{cj}}\Big)-\frac{I}{V_\parallel B_0}\partial_\vartheta\Phi_0\notag\\
&\quad+\frac{qR^2}{IV_\parallel B_0}\Big(B_0^2+\frac{m-nq}{nq}B_\varphi^2\Big)\partial_\xi\Phi_0\Big\}\partial_\psi g_{j,1}\notag\\
&+\Big\{h_0\Big[q-q_s+\frac{qR^2}{I}(\mathbf B_1\cdot\nabla\xi)\Big]\notag\\
&\quad+\frac{qR^2}{I}\Big(B_0^2+\frac{m-nq}{nq}B_\varphi^2\Big)\partial_\psi\Big(\frac{V_\parallel}{\omega_{cj}}\Big)\notag\\
&\quad+\frac{qR^2}{I}\vartheta'B_\vartheta^2\partial_\vartheta\Big(\frac{V_\parallel}{\omega_{cj}}\Big)\notag\\
&\quad-\frac{qR^2}{IV_\parallel B_0}\vartheta'B_\vartheta^2\partial_\vartheta\Phi_0\notag\\
&\quad-\frac{qR^2}{IV_\parallel B_0}\Big(B_0^2+\frac{m-nq}{nq}B_\varphi^2\Big)\partial_\psi\Phi_0\Big\}\partial_\xi g_{j,1} .\label{eq:first-a}
\end{align}
The second group contains first-order changes in coefficients, which act on the background $g_{j,0}$. In each spatial coefficient of~\eqref{eq:full} these are the term with $h_0$ and the projection of $\mathbf b_2$, the term with $h_1$ and the island coefficient, and terms proportional $\Phi_1$:
\begin{align}
&+\Big\{h_0\frac{qR^2}{I}(\mathbf b_2\cdot\nabla\vartheta)+h_1\Big[1+\frac{qR^2}{I}(\mathbf B_1\cdot\nabla\vartheta)\Big]\notag\\
&\quad+\frac{I}{V_\parallel B_0}\partial_\psi\Phi_1+\frac{qR^2\vartheta'B_\vartheta^2}{IV_\parallel B_0}\partial_\xi\Phi_1\Big\}\partial_\vartheta g_{j,0}\notag\\
&+\Big\{h_0\frac{qR^2}{I}(\mathbf b_2\cdot\nabla\psi)+h_1\frac{qR^2}{I}(\mathbf B_1\cdot\nabla\psi)-\frac{I}{V_\parallel B_0}\partial_\vartheta\Phi_1\notag\\
&\quad+\frac{qR^2}{IV_\parallel B_0}\Big(B_0^2+\frac{m-nq}{nq}B_\varphi^2\Big)\partial_\xi\Phi_1\Big\}\partial_\psi g_{j,0}\notag\\
&+\Big\{h_0\frac{qR^2}{I}(\mathbf b_2\cdot\nabla\xi)+h_1\Big[q-q_s+\frac{qR^2}{I}(\mathbf B_1\cdot\nabla\xi)\Big]\notag\\
&\quad-\frac{qR^2}{IV_\parallel B_0}\vartheta'B_\vartheta^2\partial_\vartheta\Phi_1\notag\\
&\quad-\frac{qR^2}{IV_\parallel B_0}\Big(B_0^2+\frac{m-nq}{nq}B_\varphi^2\Big)\partial_\psi\Phi_1\Big\}\partial_\xi g_{j,0} .\label{eq:first-b}
\end{align}
The third group contains the velocity terms
\begin{align}
&-\frac{eZ_j}{m_jV}\mathcal W_{j,0}
\Big(
\partial_V g_{j,1}
-\frac{2\lambda}{V}\partial_\lambda g_{j,1}
\Big)\notag\\
&-\frac{eZ_j}{m_jV}\mathcal W_{j,1}
\Big(
\partial_V g_{j,0}
-\frac{2\lambda}{V}\partial_\lambda g_{j,0}
\Big).
\label{eq:first-c}
\end{align}
All of that is equal to the collision operator acting on $g_{j,1}$
\[\frac{qR^2B_0}{IV_\parallel}C_j(g_{j,1}).\]
The quantity $\mathcal W_{j,1}$ consists of two parts. The first is expression~\eqref{eq:W0} with $\Phi_0$ replaced by $\Phi_1$. The second is the transport of $\Phi_0$ by the layer field,
\begin{align}
&\Big\{h_0\frac{qR^2}{I}(\mathbf b_2\cdot\nabla\vartheta)+h_1\Big[1+\frac{qR^2}{I}(\mathbf B_1\cdot\nabla\vartheta)\Big]\Big\}\partial_\vartheta\Phi_0\notag\\
&+\Big\{h_0\frac{qR^2}{I}(\mathbf b_2\cdot\nabla\psi)+h_1\frac{qR^2}{I}(\mathbf B_1\cdot\nabla\psi)\Big\}\partial_\psi\Phi_0\notag\\
&+\Big\{h_0\frac{qR^2}{I}(\mathbf b_2\cdot\nabla\xi)+h_1\Big[q-q_s+\frac{qR^2}{I}(\mathbf B_1\cdot\nabla\xi)\Big]\Big\}\partial_\xi\Phi_0 .\label{eq:W1}
\end{align}

\subsection{Island equations without the layer}\label{sec:thesis}

At order $a_L^0$ in the expansion~\eqref{eq:amp-exp}, we use the isolated-island solution $(g_{j,0},\Phi_0)$ as the background for the layer response. Following Ref.~\onlinecite{dud21}, we use the radial coordinate
\begin{equation}
p_\varphi=\psi-\psi_s-\frac{IV_\parallel}{\omega_{cj}} .\label{eq:pphi}
\end{equation}
The leading term $g_j^{(0)}$ in the expansion of $g_{j,0}$ in $\Delta$ is independent of $\vartheta$ at fixed $p_\varphi$, $\xi$ and velocity variables. At the next order we use the orbit average
\begin{equation}
\langle\dots\rangle_\vartheta^{p_\varphi}=
\begin{cases}
\dfrac1{2\pi}\displaystyle\int_{-\pi}^{\pi}\dots\,d\vartheta, & \lambda\le\lambda_c\\[2ex]
\dfrac1{4\pi}\displaystyle\sum_\sigma\sigma\int_{-\vartheta_b}^{\vartheta_b}\dots\,d\vartheta, & \lambda\ge\lambda_c
\end{cases} ,\label{eq:D224}
\end{equation}
taken at fixed $p_\varphi$, $\xi$, $\lambda$ and $V$. Here $\pm\vartheta_b$ are the bounce points of a trapped particle. The term containing $\partial_\vartheta g_j^{(1)}$ integrates to zero on a complete orbit. This gives the isolated-island equation [Eq.~(14) of Ref.~\onlinecite{dud21}],
\begin{align}
&\Big[\frac{q_s'}{q}p_\varphi\,\Theta(\lambda_c-\lambda)+\omega_D-\omega_{E,\xi}\Big]\frac{\partial g_j^{(0)}}{\partial\xi}\Big|_{p_\varphi,\vartheta,\lambda,V;\sigma}\notag\\
&+\Big[\frac{R^2}{I}\langle\mathbf B_1\cdot\nabla p_\varphi\rangle_\vartheta^{p_\varphi}+\omega_{E,r}\Big]\frac{\partial g_j^{(0)}}{\partial p_\varphi}\Big|_{\vartheta,\xi,\lambda,V;\sigma}\notag\\
&=\Big\langle\frac{R^2B}{IV_\parallel}C_j\big(g_j^{(0)}\big)\Big\rangle_\vartheta^{p_\varphi} .\label{eq:D220}
\end{align}
Appendix~\ref{app:island} derives Eq.~\eqref{eq:D220} and gives the magnetic and electric drift frequencies $\omega_D$, $\omega_{E,\xi}$ and $\omega_{E,r}$ in Eq.~\eqref{eq:D221}.

The characteristics of Eq.~\eqref{eq:D220} lie on contours of the drift island stream function $S$ defined in Eq.~\eqref{eq:D236}. With $\hat p_\varphi=p_\varphi/w$ and $A=(\partial S/\partial\hat p_\varphi)_\xi$, the equation becomes
\begin{equation}
 A\left.\frac{\partial g_j^{(0)}}{\partial\xi}\right|_{S,\lambda,V;\sigma}
 =\hat C_j ,
 \label{eq:island-contour}
\end{equation}
where $\hat C_j$ is the orbit-averaged collision term. For passing electrons, $p_\varphi\to\psi-\psi_s$ as $\hat\rho_{\vartheta e}\to0$. In this limit the $n=1$ stream function of Eq.~\eqref{eq:D236} reduces to $S=(\hat w/4\hat L_q)\Omega$, with the normalisation of Eq.~\eqref{eq:D231}. The drift island contours then coincide with the magnetic surfaces of Eq.~\eqref{eq:Omega}.

\providecommand{\pphi}{p_\varphi}
\providecommand{\lyr}{\mathrm{lyr}}
\providecommand{\rhoth}[1]{\hat\rho_{\vartheta #1}}
\providecommand{\Vpar}{V_\parallel}
\providecommand{\omc}{\omega_{cj}}

\section{Response equation in the island variables}\label{sec:response}

\subsection{Terms kept and terms dropped}\label{sec:kept}

We multiply Eq.~\eqref{eq:first-a}--\eqref{eq:first-c} by $a_L$ and introduce the full first-order quantities:
\begin{equation}
\mathbf B_2\equiv a_L\mathbf b_2,\qquad g_j^{\rm lyr}\equiv a_Lg_{j,1},\qquad\Phi^{\rm lyr}\equiv a_L\Phi_1 .\label{eq:lyr-def}
\end{equation}
The amplitude $a_L$ does not appear separately below.

\subsubsection{Structure of the operator}
Because we do not know how exactly the scales of the layer response change with the dominant scale of this problem $\Delta$ we are left to estimate the summands up to some accuracy. The terms of different brackets in ~\eqref{eq:first-a}--\eqref{eq:W1} act differently on the $g_j^\lyr$ and $\Phi^\lyr$: some change the rate of phase advance, some transport the amplitude along a contour of $\Omega$, and some move it across the contours. To separate these actions lets write the operator in the variables $(\Omega,\xi,\vartheta)$.

Let $X$ denote $g_j^\lyr$ or $\Phi^\lyr$ at fixed velocity variables. For the harmonic $i$ of the layer field~\eqref{eq:layer-field}:
\begin{equation}
X=\widehat X(\Omega,\xi,\vartheta)\,e^{i\zeta_i},\qquad
\zeta_i=\ell_i\xi-N_i\vartheta+\alpha_i ,\label{eq:Xhat}
\end{equation}
with $\Omega$ from~\eqref{eq:Omega}. $Re(X)$ is then the physical quantity. The derivatives of $X$ are
\begin{align}
\frac{\partial X}{\partial\psi}\Big|_{\xi,\vartheta}&=e^{i\zeta_i}\,\frac{4x}{w}\,\frac{\partial\widehat X}{\partial\Omega},\notag\\
\frac{\partial X}{\partial\vartheta}\Big|_{\psi,\xi}&=e^{i\zeta_i}\Big(-iN_i\widehat X+\frac{\partial\widehat X}{\partial\vartheta}\Big|_{\Omega,\xi}\Big),\notag\\
\frac{\partial X}{\partial\xi}\Big|_{\psi,\vartheta}&=e^{i\zeta_i}\Big(i\ell_i\widehat X+\frac{\partial\widehat X}{\partial\xi}\Big|_{\Omega,\vartheta}+n\sin n\xi\,\frac{\partial\widehat X}{\partial\Omega}\Big) ,\label{eq:Xder}
\end{align}
where $x=(\psi-\psi_s)/w$. Let $c_\vartheta$, $c_\psi$ and $c_\xi$ be the coefficients of the three derivatives in~\eqref{eq:first-a}. Substitution of~\eqref{eq:Xder} gives
\begin{align}
&c_\vartheta\frac{\partial X}{\partial\vartheta}+c_\psi\frac{\partial X}{\partial\psi}+c_\xi\frac{\partial X}{\partial\xi}
=e^{i\zeta_i}\Big\{i\big(\ell_ic_\xi-N_ic_\vartheta\big)\widehat X\notag\\
&\quad+c_\vartheta\frac{\partial\widehat X}{\partial\vartheta}\Big|_{\Omega,\xi}
+c_\xi\frac{\partial\widehat X}{\partial\xi}\Big|_{\Omega,\vartheta}
+\Big(\frac{4x}{w}\,c_\psi+n\sin n\xi\,c_\xi\Big)\frac{\partial\widehat X}{\partial\Omega}\Big\} .\label{eq:split}
\end{align}
The first term is the phase advance, the next two are the transport of the amplitude along a contour of $\Omega$, and the last is the motion across the contours.

To leading order the coefficients are those of a field line of the island: $c_\vartheta=1$, $c_\xi=q-q_s=q_s'wx$ and $c_\psi=(qR^2/I)(\mathbf B_1\cdot\nabla\psi)=-(n/4)\,q_s'w^2\sin n\xi$. The coefficient of $\partial\widehat X/\partial\Omega$ is then zero, because the field line stays on its contour, and
\begin{align}
&\Big[\frac{\partial}{\partial\vartheta}+\frac{qR^2}{I}(\mathbf B_1\cdot\nabla\psi)\frac{\partial}{\partial\psi}
+(q-q_s)\frac{\partial}{\partial\xi}\Big]X\notag\\
&=e^{i\zeta_i}\Big\{i\big[\ell_i(q-q_s)-N_i\big]\widehat X
+\frac{\partial\widehat X}{\partial\vartheta}\Big|_{\Omega,\xi}
+q_s'wx\,\frac{\partial\widehat X}{\partial\xi}\Big|_{\Omega,\vartheta}\Big\} .\label{eq:leadop}
\end{align}
The square bracket is the detuning. It is zero at the resonance~\eqref{eq:resonance}, and what remains there is the transport along the contour, of order $q_s'wx\sim\Delta$. The separate terms with $\partial/\partial\psi$ and $\partial/\partial\xi$ are larger. Let $\sigma_\Omega$ be the scale on which $\widehat X$ changes in $\Omega$. For the layer field it is the width of the envelope~\eqref{eq:Genv}. For $g_j^\lyr$ and $\Phi^\lyr$ it is determined by the solution and may be smaller. Each of the two terms contains a part of order $q_s'wx\,(n/\sigma_\Omega)\widehat X$, and these parts cancel.

A small term of~\eqref{eq:first-a} therefore cannot be compared only with the largest term of its own bracket. An addition $\delta c_\xi$ to $q-q_s$ shifts the resonance by the relative amount $\delta c_\xi/(q-q_s)$. It also gives motion across the contours, which has nothing to cancel with and relative to the transport along the contour is of order
\begin{equation}
\frac{n}{\sigma_\Omega}\,\frac{\delta c_\xi}{q-q_s} .\label{eq:cross-ratio}
\end{equation}
An addition $\delta c_\psi$ gives motion across the contours of relative order $4\,\delta c_\psi/(q_s'w^2\sigma_\Omega)$. With these rules we drop the following terms.
\begin{itemize}
\item The difference $h_0-1$ is of order $\varepsilon^2\Delta^2$. It multiplies the whole operator~\eqref{eq:leadop} and gives no motion across the contours.
\item The projections of $\mathbf B_1$ on $\nabla\vartheta$ and $\nabla\xi$. The first is of order $\varepsilon^2\Delta^2$ relative to unity, the second of order $\varepsilon^2\Delta/q^2$ relative to $q-q_s$. By~\eqref{eq:cross-ratio} the second requires $n\varepsilon^2\Delta/q^2\ll\sigma_\Omega$, which is satisfied according to \eqref{eq:sc-cond}
\item The part $(m-nq)/(nq)\approx-q_s'wx/q_s\sim\Delta$ of the factor next to $B_0^2$ in the drifts. It is a correction of relative order $\Delta$ to drifts that are kept.
\item The electric drift terms with $\vartheta'B_\vartheta^2$, which are smaller than the electric drift terms kept by $\varepsilon^2\Delta/q^2$.
\item In $\mathcal W_{j,0}$, the terms with $\mathbf B_1\cdot\nabla\psi$ and $\partial_\xi\Phi_0$. They describe the slow change of $\Phi_0$ along the contour. For passing particles they are of order $e\Phi_0/T_j\sim\Delta$ relative to the transport along the contour, for trapped particles of order $e\Phi_0/(\varepsilon T_j)$.
\item The terms in the source proportional $h_1$. They multiply the derivative of $g_{j,0}$ along the field line of the island, which is zero for passing electrons as $\rhoth{e}\to0$.
\end{itemize}
The drifts across the contours are kept.
\subsubsection{Response equation in the variables \texorpdfstring{$(\psi,\xi,\vartheta)$}{(psi, xi, theta)}}

After the small terms are dropped, the response equation in the variables $(\psi,\xi,\vartheta)$ becomes
\begin{align}
&\Big\{1-I\partial_\psi\Big(\frac{V_\parallel}{\omega_{cj}}\Big)+\frac{I}{V_\parallel B_0}\partial_\psi\Phi_0\Big\}\partial_\vartheta g_j^{\rm lyr}\notag\\
&+\Big\{\frac{qR^2}{I}(\mathbf B_1\cdot\nabla\psi)+I\partial_\vartheta\Big(\frac{V_\parallel}{\omega_{cj}}\Big)\notag\\
&\quad-\frac{I}{V_\parallel B_0}\partial_\vartheta\Phi_0+\frac{qR^2B_0}{IV_\parallel}\partial_\xi\Phi_0\Big\}\partial_\psi g_j^{\rm lyr}\notag\\
&+\Big\{q-q_s+\frac{qR^2B_0^2}{I}\partial_\psi\Big(\frac{V_\parallel}{\omega_{cj}}\Big)+\frac{qR^2B_\vartheta^2}{I}\vartheta'\partial_\vartheta\Big(\frac{V_\parallel}{\omega_{cj}}\Big)\notag\\
&\quad-\frac{qR^2B_0}{IV_\parallel}\partial_\psi\Phi_0\Big\}\partial_\xi g_j^{\rm lyr}\notag\\
&-\frac{eZ_j}{m_jV}\Big\{\Big[1-I\partial_\psi\Big(\frac{V_\parallel}{\omega_{cj}}\Big)\Big]\partial_\vartheta\Phi_0+I\partial_\vartheta\Big(\frac{V_\parallel}{\omega_{cj}}\Big)\partial_\psi\Phi_0\Big\}\notag\\
&\qquad\times\Big(\partial_V-\frac{2\lambda}{V}\partial_\lambda\Big)g_j^{\rm lyr}\notag\\
&=\frac{qR^2B_0}{IV_\parallel}C_j\big(g_j^{\rm lyr}\big)-(\text{source }\eqref{eq:src-psi}) .\label{eq:resp-psi}
\end{align}
The source is everything in~\eqref{eq:first-a}--\eqref{eq:W1} that acts on the background:
\begin{align}
&\frac{qR^2}{I}\Big[(\mathbf B_2\cdot\nabla\vartheta)\,\partial_\vartheta+(\mathbf B_2\cdot\nabla\psi)\,\partial_\psi+(\mathbf B_2\cdot\nabla\xi)\,\partial_\xi\Big]g_{j,0}\notag\\
&+\frac{I}{V_\parallel B_0}\Big[\partial_\psi\Phi^{\rm lyr}\,\partial_\vartheta g_{j,0}-\partial_\vartheta\Phi^{\rm lyr}\,\partial_\psi g_{j,0}\Big]\notag\\
&+\frac{qR^2B_0}{IV_\parallel}\Big[\partial_\xi\Phi^{\rm lyr}\,\partial_\psi g_{j,0}-\partial_\psi\Phi^{\rm lyr}\,\partial_\xi g_{j,0}\Big]\notag\\
&-\frac{eZ_j}{m_jV}\mathcal W_j^{\rm lyr}\Big(\partial_V-\frac{2\lambda}{V}\partial_\lambda\Big)g_{j,0} .\label{eq:src-psi}
\end{align}
Where $\mathcal W_j^\lyr$ is:
\begin{align}
\mathcal W_j^{\rm lyr}={}&\Big[1-I\partial_\psi\Big(\frac{V_\parallel}{\omega_{cj}}\Big)\Big]\partial_\vartheta\Phi^{\rm lyr}\notag\\
&+\Big[\frac{qR^2}{I}(\mathbf B_1\cdot\nabla\psi)+I\partial_\vartheta\Big(\frac{V_\parallel}{\omega_{cj}}\Big)\Big]\partial_\psi\Phi^{\rm lyr}\notag\\
&+\Big[q-q_s+\frac{qR^2B_0^2}{I}\partial_\psi\Big(\frac{V_\parallel}{\omega_{cj}}\Big)\notag\\
&\quad+\frac{qR^2B_\vartheta^2}{I}\vartheta'\partial_\vartheta\Big(\frac{V_\parallel}{\omega_{cj}}\Big)\Big]\partial_\xi\Phi^{\rm lyr}\notag\\
&+\frac{qR^2}{I}(\mathbf B_2\cdot\nabla\Phi_0) .\label{eq:Wlyr}
\end{align}
The terms of~\eqref{eq:Wlyr} with the derivatives of $\Phi^\lyr$ are the derivative of $\Phi^\lyr$ along the particle orbit in the island field. Unlike the corresponding terms with $\Phi_0$ in $\mathcal W_{j,0}$, they cannot be dropped: $\Phi^\lyr$ has the form~\eqref{eq:Xhat}, therefore the terms with $\partial_\vartheta\Phi^\lyr$ and $\partial_\xi\Phi^\lyr$ together give the detuning, of order $N_i\Phi^\lyr$, while the parts with $\partial\widehat\Phi^\lyr/\partial\Omega$ cancel between the terms with $\partial_\psi\Phi^\lyr$ and $\partial_\xi\Phi^\lyr$.

\subsection{\texorpdfstring{Transition from $\psi$ to $p_\varphi$}{Transition to canonical momentum}}\label{sec:pphi}

We use the radial coordinate $p_\varphi$ defined in Eq.~\eqref{eq:pphi}. In the coefficient of $\partial_{\pphi}g_j^\lyr$, the radial magnetic drift cancels the contribution from poloidal streaming. The electric drift in the $(\psi,\vartheta)$ plane and the electric acceleration likewise give equal and opposite radial contributions. With $q-q_s\simeq q_s'(\psi-\psi_s)$, division of~\eqref{eq:resp-psi} by $q$ gives
\begin{align}
&\frac1q\Big[1-I\partial_\psi\Big(\frac{V_\parallel}{\omega_{cj}}\Big)+\frac{I}{V_\parallel B_0}\partial_\psi\Phi_0\Big]\frac{\partial g_j^{\rm lyr}}{\partial\vartheta}\Big|_{p_\varphi,\xi}\notag\\
&+\Big[\frac{R^2}{I}(\mathbf B_1\cdot\nabla p_\varphi)+\frac{R^2B_0}{IV_\parallel}\frac{\partial\Phi_0}{\partial\xi}\Big|_{\psi,\vartheta}\Big]\frac{\partial g_j^{\rm lyr}}{\partial p_\varphi}\notag\\
&+\Big[\frac{q_s'}{q}\Big(p_\varphi+\frac{IV_\parallel}{\omega_{cj}}\Big)+\frac{R^2B_0^2}{I}\frac{\partial}{\partial\psi}\Big|_\vartheta\Big(\frac{V_\parallel}{\omega_{cj}}\Big)\notag\\
&\quad+\frac{R^2B_\vartheta^2}{I}\vartheta'\frac{\partial}{\partial\vartheta}\Big|_\psi\Big(\frac{V_\parallel}{\omega_{cj}}\Big)-\frac{R^2B_0}{IV_\parallel}\frac{\partial\Phi_0}{\partial\psi}\Big|_{\xi,\vartheta}\Big]\frac{\partial g_j^{\rm lyr}}{\partial\xi}\Big|_{p_\varphi,\vartheta}\notag\\
&-\frac{eZ_j}{m_jqV}\frac{\partial\Phi_0}{\partial\vartheta}\Big|_{p_\varphi,\xi}\Big(\partial_V-\frac{2\lambda}{V}\partial_\lambda\Big)g_j^{\rm lyr}\notag\\
&=\frac{R^2B_0}{IV_\parallel}C_j\big(g_j^{\rm lyr}\big)-(\text{source }\eqref{eq:source}) .\label{eq:resp-p}
\end{align}
The coefficients have the same structure as those in the isolated-island equation~\eqref{eq:D216} of Appendix~\ref{app:island}. Here, they all act on $g_j^\lyr$, which varies with $\vartheta$ at fixed $\pphi$ and $\xi$.

For the island background $g_{j,0}=g_j^{(0,0)}(S,\lambda,V;\sigma)$, the contours of constant $S$ depend on $\pphi/w$ and $\xi$ at fixed velocity variables, with $\partial S/\partial\pphi=A/w$ by~\eqref{eq:SA}. The source in~\eqref{eq:resp-p} is
\begin{align}
&\frac{R^2}{I}(\mathbf B_2\cdot\nabla S)\,\frac{\partial g_j^{(0,0)}}{\partial S}\notag\\
&+\frac{R^2B_0}{IV_\parallel}\Big[\frac{A}{w}\frac{\partial\Phi^{\rm lyr}}{\partial\xi}\Big|_{\psi,\vartheta}-\frac{\partial S}{\partial\xi}\frac{\partial\Phi^{\rm lyr}}{\partial\psi}\Big|_{\xi,\vartheta}\Big]\frac{\partial g_j^{(0,0)}}{\partial S}\notag\\
&-\frac{eZ_j}{m_jqV}\mathcal W_j^{\rm lyr}\Big(\partial_V-\frac{2\lambda}{V}\partial_\lambda\Big)g_j^{(0,0)}\Big|_{p_\varphi} .\label{eq:source}
\end{align}
The first two lines give transport across $S$ by the layer field and the $\mathbf{\nabla}\Phi^\lyr\times\mathbf{B}$ drift, respectively. The last line gives the work done by electric potential from~\eqref{eq:Wlyr}.

\subsection{Magnetic source: projections of the layer field}\label{sec:curl}

We need the projections of the field $\mathbf B_2=\nabla\times(A_{2\parallel}\mathbf b)$. In the coordinates $(\psi,\vartheta,\xi)$ with the Jacobian $qR^2/I$ the curl gives
\begin{align}
\frac{qR^2}{I}(\mathbf B_2\cdot\nabla\psi)&=\partial_\vartheta(A_{2\parallel}b_\xi)-\partial_\xi(A_{2\parallel}b_\vartheta)\notag\\
\frac{qR^2}{I}(\mathbf B_2\cdot\nabla\vartheta)&=\partial_\xi(A_{2\parallel}b_\psi)-\partial_\psi(A_{2\parallel}b_\xi)\notag\\
\frac{qR^2}{I}(\mathbf B_2\cdot\nabla\xi)&=\partial_\psi(A_{2\parallel}b_\vartheta)-\partial_\vartheta(A_{2\parallel}b_\psi) ,\label{eq:curl}
\end{align}
where $b_\psi$, $b_\vartheta$, $b_\xi$ are the covariant components of the unit vector, $\mathbf b=b_\psi\nabla\psi+b_\vartheta\nabla\vartheta+b_\xi\nabla\xi$. To leading order $\mathbf b$ is directed along $\mathbf B_0$, and then
\begin{equation}
b_\xi=\frac{I}{B_0},\qquad b_\vartheta=\frac{qR^2B_\vartheta^2}{IB_0}+\frac{q_sI}{B_0} .\label{eq:bcov}
\end{equation}

For electrons the orbit is narrow, $\pphi=\psi-\psi_s+O(\rho_{\theta e}/r)$, and the function S is proportional to $\Omega$ so the source \eqref{eq:source} only contains the combination $\mathbf B_2\cdot\nabla\Omega$. Therefore for a single harmonic $A_{2\parallel}=A_iG_i(\Omega)\cos\zeta_i$, Eqs.~\eqref{eq:curl} and~\eqref{eq:Omega} give
\begin{align}
\frac{qR^2}{I}(\mathbf B_2\cdot\nabla\Omega)={}&\frac{4(\psi-\psi_s)}{w^2}\Big[\partial_\vartheta(A_{2\parallel}b_\xi)-\partial_\xi(A_{2\parallel}b_\vartheta)\Big]\notag\\
&+n\sin n\xi\,\Big[\partial_\psi(A_{2\parallel}b_\vartheta)-\partial_\vartheta(A_{2\parallel}b_\psi)\Big].
\end{align}
After terms with $G'$ canceling out, one gets
\begin{align}
&\frac{qR^2}{I}(\mathbf B_2\cdot\nabla\Omega)\notag\\
&=A_iG_i\sin\zeta_i\Big[\frac{4(\psi-\psi_s)}{w^2}\big(N_ib_\xi+\ell_ib_\vartheta\big)-n\sin n\xi\;N_ib_\psi\Big]\notag\\
&\quad+A_iG_i\cos\zeta_i\Big[\frac{4(\psi-\psi_s)}{w^2}\big(\partial_\vartheta b_\xi-\partial_\xi b_\vartheta\big)\notag\\
&\qquad+n\sin n\xi\,\big(\partial_\psi b_\vartheta-\partial_\vartheta b_\psi\big)\Big] .\label{eq:Om-after}
\end{align}
The biggest contribution comes from the terms proportional to $1/w$. Among those two, only the one that is proportional to $\ell_i\sim1/\Delta$ is left. Substituting~\eqref{eq:bcov}, we find
\begin{align}
N_ib_\xi+\ell_ib_\vartheta&=\frac{N_iI}{B_0}+\frac{\ell_iq_sI}{B_0}+\frac{\ell_iqR^2B_\vartheta^2}{IB_0}\notag\\
&=\frac{m_iI}{B_0}+\big[m_i+\ell_i(q-q_s)-N_i\big]\frac{R^2B_\vartheta^2}{IB_0},\notag\\
m_i&\equiv\ell_iq_s+N_i .\label{eq:mi}
\end{align}
At the resonance~\eqref{eq:resonance} the square bracket in the second line equals $m_i$, and with $R^2B_0^2=I^2+R^2B_\vartheta^2$ the whole expression equals $m_iR^2B_0/I$. To leading order
\begin{equation}
\frac{qR^2}{I}(\mathbf B_2\cdot\nabla\Omega)\approx\frac{4(\psi-\psi_s)}{w^2}\;m_i\frac{R^2B_0}{I}\;A_iG_i(\Omega)\,\sin\zeta_i .\label{eq:B2gradOm}
\end{equation}
For several harmonics the sum over $i$ is taken.

As it was noted in ~\ref{sec:thesis} if we were looking at the particles whose Larmor radius is not small, the contours of $S$ would not coincide with the contours of $\Omega$, and the terms with $G_i'$ do not cancel completely. In that case, the full expression must be used in the source.

\subsection{Phase-weighted average over \texorpdfstring{$\theta$}{the poloidal angle}}\label{sec:phase-average}
\subsubsection{Passing electrons}\label{sec:passing}

For an isolated island, averaging Eq.~\eqref{eq:D219} over $\vartheta$ at fixed $p_\varphi$ and $\xi$ gives Eq.~\eqref{eq:D220}. The whole perturbation was built around the fact that the island size itself is small compared to the equilibrium scale. This revealed the fact that most of the poloidal symmetry sits in the $g_j^{(0,0)}$ term. In the case with the layer we had to linearize the system with respect to the amplitude of the perturbation, retaining linear contribution only. Therefore, the response $g^\lyr$ is proportional to the phase of the perturbation $\exp(i\zeta_i)$ therefore it is periodic in $\vartheta$ at fixed $\pphi$ and $\xi$ . The source~\eqref{eq:source} contains $\sin\zeta_i$ with $\zeta_i=\ell_i\xi-N_i\vartheta+\alpha_i$. At fixed $\pphi$, $\xi$ it oscillates in $\vartheta$ with the harmonic number $N_i\neq0$, therefore it is also periodic in $\vartheta$, which means that the $\vartheta$-average of all terms of~\eqref{eq:resp-p} vanish.

What we need is to capture exactly how $g^\lyr$ oscillates while the trajectory of the particle winds around the island in the layer. For that we are going to expand $g^\lyr$ in the harmonics of this oscillation and perform a weighted average for each of them.

We consider passing particles, $\lambda<\lambda_c$. The second and third square brackets in~\eqref{eq:resp-p} are the coefficients of $\partial g_j^\lyr/\partial\pphi$ and $\partial g_j^\lyr/\partial\xi$. We denote them by $b_j$ and $k_j$. Their averages over $\vartheta$ are known from~\eqref{eq:D220}: they equal $(R^2/I)\langle\mathbf B_1\cdot\nabla\pphi\rangle_\vartheta^{\pphi}+\omega_{E,r}$ and $(q_s'/q)\pphi+\omega_D-\omega_{E,\xi}$ correspondingly. The oscillating parts are denoted by $\tilde b_j$ and $\tilde k_j$, explicitly,
\begin{align}
\tilde k_j(\vartheta)\equiv{}&\frac{q_s'}{q}\frac{IV_\parallel}{\omega_{cj}}+\frac{R^2B_0^2}{I}\frac{\partial}{\partial\psi}\Big|_\vartheta\Big(\frac{V_\parallel}{\omega_{cj}}\Big)\notag\\
&+\frac{R^2B_\vartheta^2}{I}\vartheta'\frac{\partial}{\partial\vartheta}\Big|_\psi\Big(\frac{V_\parallel}{\omega_{cj}}\Big)\notag\\
&-\frac{R^2B_0}{IV_\parallel}\frac{\partial\Phi_0}{\partial\psi}\Big|_{\xi,\vartheta}-\omega_D+\omega_{E,\xi} .\label{eq:ktilde}
\end{align}
\begin{align}
\tilde b_j(\vartheta)
={}&
\frac{R^2}{I}\,\mathbf B_1\!\cdot\nabla p_\varphi
-
\left\langle
\frac{R^2}{I}\,\mathbf B_1\!\cdot\nabla p_\varphi
\right\rangle_\vartheta^{p_\varphi}\notag\\
&+
\frac{R^2B_0}{IV_\parallel}
\left.\frac{\partial\Phi_0}{\partial\xi}\right|_{\psi,\vartheta}
-
\underbrace{\left\langle
\frac{R^2B_0}{IV_\parallel}
\left.\frac{\partial\Phi_0}{\partial\xi}\right|_{\psi,\vartheta}
\right\rangle_\vartheta^{p_\varphi}}_{\displaystyle \omega_{E,r}} .\label{eq:btilde}
\end{align}
By construction the averages of $\tilde b_j$ and $\tilde k_j$ over $\vartheta$ are zero. We define the phase and, for every integer $k$, the averaged response:
\begin{align}
\Lambda_j(\vartheta)\equiv{}&N_i\vartheta+\ell_iq\int_0^\vartheta\tilde k_j\,d\vartheta'\notag\\
&-\ell_iq\,\Big\langle\int_0^\vartheta\tilde k_j\,d\vartheta'\Big\rangle_\vartheta^{p_\varphi}\notag\\
\bar g_k(p_\varphi,\xi,\lambda,V;\sigma)\equiv{}&\big\langle e^{i(\Lambda_j+k\vartheta)}g_j^{\rm lyr}\big\rangle_\vartheta^{p_\varphi} .\label{eq:Lambda}
\end{align}
The indices $j$ and lyr of $\bar g_k$ are omitted. These quantities have the following properties. (i)~At fixed $\pphi$ and $\xi$ one has $\partial\Lambda_j/\partial\vartheta=N_i+\ell_iq\tilde k_j$. (ii)~The function $\exp[i(\Lambda_j-N_i\vartheta)]$ is periodic in $\vartheta$, and so is $g_j^\lyr$. The Fourier series of their product gives
\begin{equation}
g_j^{\rm lyr}=\sum_{k=-\infty}^{\infty}\bar g_k\,e^{-i(\Lambda_j+k\vartheta)},\label{eq:exp}
\end{equation}
where $\langle e^{i(\Lambda_j+k\vartheta)}e^{-i(\Lambda_j+k'\vartheta)}\rangle_\vartheta^{\pphi}=\delta_{kk'}$. The amplitude $\bar g_k$ belongs to the harmonic with the number $N_i+k$. (iii)~Due to ~(i) we can define the phase up to an additive function of $\pphi$, $\xi$ and the velocity variables. In~\eqref{eq:Lambda} this function is chosen so that the average of $\Lambda_j-N_i\vartheta$ over $\vartheta$ is zero. The averages of $\partial\Lambda_j/\partial\xi$ and $\partial\Lambda_j/\partial\pphi$ are then zero as well. (iv)~Since $\tilde k_j$ depends on $\Phi_0$, which is a function of $\xi$ and $\pphi$, means that $\Lambda_j$ also depends on $\xi$ and $\pphi$, and the derivatives with respect to them do not commute with the multiplication by the weight:
\begin{equation}
\Big\langle e^{i(\Lambda_j+k\vartheta)}\frac{\partial g_j^{\rm lyr}}{\partial\xi}\Big\rangle_\vartheta^{p_\varphi}=\frac{\partial\bar g_k}{\partial\xi}-i\Big\langle e^{i(\Lambda_j+k\vartheta)}g_j^{\rm lyr}\frac{\partial\Lambda_j}{\partial\xi}\Big\rangle_\vartheta^{p_\varphi} ,\label{eq:comm}
\end{equation}
and the same holds for $\partial/\partial\pphi$.

Multiplying Eq.~\eqref{eq:resp-p} by $\exp[i(\Lambda_j+k\vartheta)]$, applying the average~\eqref{eq:D224} and substituting the expansion~\eqref{eq:exp} gives one equation for every $k$. It contains the left-hand side of the island Eq.~\eqref{eq:D220} acting on $\bar g_k$, one new term $-[i(N_i+k)/q]\,\bar g_k$, and sums over the other amplitudes $\bar g_{k'}$ [Eq.~\eqref{eq:avg123}]. The coefficients of these sums are the Fourier harmonics of $\tilde k_j$, $\tilde b_j$ and of the derivatives of $\Lambda_j$ along the orbit. For electrons the sums are small under the conditions~\eqref{eq:sc-cond} and are dropped. Changing from $(p_\varphi,\xi)$ to $(S,\xi)$ then gives the response along the same contours as Eq.~\eqref{eq:island-contour},
\begin{align}
&A\,\frac{\partial\bar g_k}{\partial\xi}\Big|_{S,\lambda,V;\sigma}-\frac{i(N_i+k)}{q}\,\bar g_k\notag\\
&=\Big\langle e^{i(\Lambda_j+k\vartheta)}\frac{R^2B}{IV_\parallel}C_j\big(g_j^{\rm lyr}\big)\Big\rangle_\vartheta^{p_\varphi}\notag\\
&\quad-\Big\langle e^{i(\Lambda_j+k\vartheta)}\frac{R^2}{I}(\mathbf B_2\cdot\nabla S)\Big\rangle_\vartheta^{p_\varphi}\frac{\partial g_j^{(0,0)}}{\partial S}\notag\\
&\quad-\Big\langle e^{i(\Lambda_j+k\vartheta)}\frac{R^2B_0}{IV_\parallel}\Big[\frac Aw\frac{\partial\Phi^{\rm lyr}}{\partial\xi}\notag\\
&\qquad-\frac{\partial S}{\partial\xi}\frac{\partial\Phi^{\rm lyr}}{\partial\psi}\Big]\Big\rangle_\vartheta^{p_\varphi}\frac{\partial g_j^{(0,0)}}{\partial S}\notag\\
&\quad+\Big\langle e^{i(\Lambda_j+k\vartheta)}\frac{eZ_j}{m_jqV}\mathcal W_j^{\rm lyr}\Big(\partial_V-\frac{2\lambda}{V}\partial_\lambda\Big)g_j^{(0,0)}\Big\rangle_\vartheta^{p_\varphi} .\label{eq:resp-S}
\end{align}
Appendix~\ref{app:checks} gives the derivation. The derivative $\partial g_j^{(0,0)}/\partial S$ has been taken out of the average because at fixed $\pphi$, $\xi$ it does not depend on $\vartheta$.

The average is taken over $\vartheta$ at fixed $\pphi$ and $\xi$. The weight removes the dependence on $\vartheta$, but the part $\ell_i\xi$ of the phase $\zeta_i$ remains: $\bar g_k=\widehat g_k(S,\xi)\exp(i\ell_i\xi)$, where $\widehat g_k$ is the amplitude and $\ell_i\sim1/\Delta$. The left-hand side of~\eqref{eq:resp-S} is then
\begin{equation}
e^{i\ell_i\xi}\Big\{\frac iq\big[\ell_iqA-N_i-k\big]\widehat g_k+A\,\frac{\partial\widehat g_k}{\partial\xi}\Big|_S\Big\} .\label{eq:detuning}
\end{equation}
The first term is the detuning from the resonance. It is of order unity but vanishes at the secondary resonance of the harmonic $k$, $\ell_iqA=N_i+k$. The second term is the change of the amplitude along the contour. To leading order $A=q_s'wx/q$ with $x=\left(\psi-\psi_s\right)/w=\pphi/w +(IV_\parallel/\omega_{cj})/w$, so that this term is of order $\Delta$.

The source contains $\exp(i\zeta_i)$, and the weight with $k=0$ removes exactly the part $-N_i\vartheta$ of its phase. The source therefore drives the harmonic $k=0$ directly. We call it the main harmonic. At its resonance, $\ell_iqA=N_i$, the term that remains on the left of~\eqref{eq:resp-S} is
\begin{equation}
\mathcal T_*\equiv\frac{q_s'wx}{q}\,\bar g_{0*} ,\label{eq:Tstar}
\end{equation}
where $\bar g_{k*}$ is some characteristic value of $|\widehat g_k|$. We use it as a reference term to compare all other terms of \eqref{eq:resp-p}-\eqref{eq:source} in the Appendix~\ref{app:checks}. For the $k\neq0$ components at the resonance the detuning becomes $-(ik/q)\,\widehat g_k$.

For electrons Eq.~\eqref{eq:resp-S} is closed once the collision term is written through the amplitudes. With the collision operator~\eqref{eq:coll-op},
\begin{align}
&\Big\langle e^{i(\Lambda_e+k\vartheta)}\frac{R^2B}{IV_\parallel}C_e\big(g_e^{\rm lyr}\big)\Big\rangle_\vartheta^{p_\varphi}\notag\\
&=\frac{2\sigma(\nu_{ee}+\nu_{ei})}{V}\sum_{k'}\Big\langle e^{i(k-k')\vartheta}\,\frac{R^2}{I}\notag\\
&\qquad\times\frac{\partial}{\partial\lambda}\Big|_\psi\Big(\lambda(1-\lambda B_0)^{1/2}\frac{\partial\bar g_{k'}}{\partial\lambda}\Big|_\psi\Big)\Big\rangle_\vartheta^{p_\varphi}\notag\\
&\quad+\Big\langle e^{i(\Lambda_e+k\vartheta)}\frac{R^2B_0}{I}\frac{f_e^M}{V_{Te}^2}\Big[\nu_{ee}\,\bar u_{\parallel e}\big(g_e^{\rm lyr}\big)\notag\\
&\qquad+2\nu_{ei}\,u_{\parallel i}\big(g_i^{\rm lyr}\big)\Big]\Big\rangle_\vartheta^{p_\varphi} .\label{eq:pe-coll-S}
\end{align}
The first term is the pitch angle scattering, the second is the momentum conservation term. The terms that appear because $\Lambda_e$ depends on $\lambda$ are dropped (Appendix~\ref{app:checks}).

The derivative with respect to $\lambda$ in the scattering term is taken at fixed position. A collision changes $V_\parallel$ and not the position, so it changes $\pphi$ and moves the electron to another contour of $S$:
\begin{equation}
\frac{\partial\bar g_k}{\partial\lambda}\Big|_\psi=\frac{\partial\bar g_k}{\partial\lambda}\Big|_S+\frac{\partial S}{\partial\lambda}\Big|_\psi\,\frac{\partial\bar g_k}{\partial S} .\label{eq:pe-dS}
\end{equation}
To first order in $\varepsilon$ Eq.~\eqref{eq:pe-dlamS} gives
\begin{equation}
\frac{\partial S}{\partial\lambda}\Big|_\psi\approx-A\rhoth{e}\,\sigma\hat VB_0(\psi)\,\varepsilon\cos\vartheta\,\frac{\lambda B_0(\psi)}{4[1-\lambda B_0(\psi)]^{3/2}} ,\label{eq:pe-dS1}
\end{equation}
where $B_0(\psi,\vartheta)\approx B_0(\psi)(1-\varepsilon\cos\vartheta)$, $\hat V=V/V_{Te}$ and $\rhoth{e}$ is taken at $B_0(\psi)$. Away from the trapped--passing boundary the second term of~\eqref{eq:pe-dS} relative to the first is of order $4x\varepsilon\rhoth{e}/\sigma_\Omega$ or smaller, where $\sigma_\Omega$ is the scale of the amplitude across the contours in units of $\Omega$. It varies as $\cos\vartheta$, and in the element $k'=k$ it enters only together with the factor $\varepsilon$ of the scattering coefficient or in the second order. When this ratio is small the second term is dropped. Then $R^2/I$ and $\exp[i(k-k')\vartheta]$ do not depend on $\lambda$, the derivative is taken out of the average, and the scattering term of~\eqref{eq:pe-coll-S} is
\begin{align}
&\frac{2\sigma(\nu_{ee}+\nu_{ei})}{V}\sum_{k'}\frac{\partial}{\partial\lambda}\Big[\lambda\,
\Big\langle e^{i(k-k')\vartheta}\frac{R^2}{I}\notag\\
&\qquad\times(1-\lambda B_0)^{1/2}\Big\rangle_\vartheta^{p_\varphi}\,
\frac{\partial\bar g_{k'}}{\partial\lambda}\Big] ,\label{eq:pe-coll}
\end{align}
with the derivatives at fixed $S$. The element $k'=k$ is the collision operator of the island Eq.~\eqref{eq:D220}. As noted in Sec.~\ref{sec:kept}, the scale of the response across the contours is determined by the solution and may be smaller than the width of the envelope. In that case the second term of~\eqref{eq:pe-dS} is not small, and the scattering term must be kept in the form of~\eqref{eq:pe-coll-S}.

The neighbouring harmonics follow from the equations for the $k\neq0$ components. Away from the point $\ell_iqA=N_i+k$ the second term of~\eqref{eq:detuning} is smaller than the detuning by the factor $q_s'wx/|k|$. Without it and without collisions $\widehat g_k$ is a sum of contributions from the source and from the main harmonic. The magnetic part of the source contributes
\begin{align}
&\frac{iq\,e^{-i\ell_i\xi}}{\ell_iqA-N_i-k}\,
\Big\langle e^{i(\Lambda_e+k\vartheta)}\frac{R^2}{I}(\mathbf B_2\cdot\nabla S)\Big\rangle_\vartheta^{p_\varphi}\notag\\
&\times\frac{\partial g_e^{(0,0)}}{\partial S},\qquad k\neq0 .\label{eq:pe-side}
\end{align}
At the resonance of the main harmonic the denominator equals $-k$. This contribution is the displacement of a field line across the contours of $S$ by the harmonics of the layer field with the poloidal numbers $N_i+k$, multiplied by the gradient of the background. It does not accumulate from one turn to the next. The contribution of the main harmonic to $\widehat g_{\pm1}$ is proportional to $\widehat g_0$. It comes through the oscillating parts of $k_e$ and $b_e$, and through the change of the energy in $\Phi_0$ along the orbit, Eq.~\eqref{eq:pe-energy}. In Eq.~\eqref{eq:pe-main} this contribution would change the collision term of the main harmonic by the relative amount given by the first two terms of~\eqref{eq:pe-ratio} multiplied by~\eqref{eq:pe-W1}, and it is not kept. The amplitudes with $k=\pm1$ are small compared with the main one [Eq.~\eqref{eq:pe-ratio}], and those with $|k|\ge2$ are smaller by a further factor $\varepsilon$ if the same holds for the harmonics of $\Phi_0$ in $\vartheta$.

In the equation for $k=0$ we keep the harmonics $k'=0,\pm1$ in the scattering term, taken in the form~\eqref{eq:pe-coll}:
\begin{align}
&A\,\frac{\partial\bar g_0}{\partial\xi}\Big|_{S,\lambda,V;\sigma}-\frac{iN_i}{q}\,\bar g_0\notag\\
&=\frac{2\sigma(\nu_{ee}+\nu_{ei})}{V}\sum_{k'=0,\pm1}\frac{\partial}{\partial\lambda}\Big[\lambda\,
\Big\langle e^{-ik'\vartheta}\frac{R^2}{I}\notag\\
&\qquad\times(1-\lambda B_0)^{1/2}\Big\rangle_\vartheta^{p_\varphi}\,\frac{\partial\bar g_{k'}}{\partial\lambda}\Big]\notag\\
&\quad+\Big\langle e^{i\Lambda_e}\frac{R^2B_0}{I}\frac{f_e^M}{V_{Te}^2}\Big[\nu_{ee}\,\bar u_{\parallel e}\big(g_e^{\rm lyr}\big)
+2\nu_{ei}\,u_{\parallel i}\big(g_i^{\rm lyr}\big)\Big]\Big\rangle_\vartheta^{p_\varphi}\notag\\
&\quad-\big\langle e^{i\Lambda_e}\,(\text{source }\eqref{eq:source})\big\rangle_\vartheta^{p_\varphi} ,\label{eq:pe-main}
\end{align}
where only the contribution~\eqref{eq:pe-side} to $\widehat g_{\pm1}=\bar g_{\pm1}\exp(-i\ell_i\xi)$ is kept. The term $k'=0$ is the collision operator of the island equation acting on the main harmonic. The terms $k'=\pm1$ are the contribution of the neighbouring harmonics. In this approximation they do not contain $\bar g_0$. Their scattering coefficients are not small compared with that of the term $k'=0$ [Eq.~\eqref{eq:pe-W1}], but they multiply the small amplitudes $\bar g_{\pm1}$.

In Eqs.~\eqref{eq:resp-S}--\eqref{eq:pe-main} the layer field stands only in the source: they describe the linear response along the unperturbed contour. Near the trapped--passing boundary the estimates of Appendix~\ref{app:checks} are not uniform, and the passing response has to be matched there to the trapped one.

\subsubsection{Jump of the response at the resonance}\label{sec:jump}

The form of the chaotic layer has an important feature which we are going to discuss next. Lets consider passing electrons in the limit $\rhoth{e}\to0$. Then $\pphi=\psi-\psi_s$, and Eq.~\eqref{eq:D236} reduces to
\begin{equation}
S=\frac{q_s'w}{4q}\,\Omega,\qquad x=\frac{\psi-\psi_s}{w} .\label{eq:jump-S}
\end{equation}
The change of $q$ across the layer is of order $\Delta$ and is neglected here. It is simpler to return to Eq.~\eqref{eq:resp-p} before the averaging. We multiply it by $q$ and keep the magnetic terms only, without the drifts, $\Phi^\lyr$ and collisions:
\begin{align}
&\frac{\partial g_e^{\rm lyr}}{\partial\vartheta}
-nq_s\tilde\psi\sin n\xi\,\frac{\partial g_e^{\rm lyr}}{\partial\psi}
+q_s'(\psi-\psi_s)\frac{\partial g_e^{\rm lyr}}{\partial\xi}\notag\\
&=-\frac{qR^2}{I}(\mathbf B_2\cdot\nabla S)\,\frac{\partial g_e^{(0,0)}}{\partial S} .\label{eq:jump-eq}
\end{align}
The left-hand side is the derivative $dg_e^\lyr/d\vartheta$ along a field line of $\mathbf B_0+\mathbf B_1$,
\begin{equation}
\frac{d\psi}{d\vartheta}=-nq_s\tilde\psi\sin n\xi,\qquad
\frac{d\xi}{d\vartheta}=q_s'(\psi-\psi_s) .\label{eq:jump-line}
\end{equation}
On this line $S$ is constant:
\begin{align}
\frac{dS}{d\vartheta}&=\frac{q_s'w}{4q}\Big[\frac{4(\psi-\psi_s)}{w^2}\,\frac{d\psi}{d\vartheta}
+n\sin n\xi\,\frac{d\xi}{d\vartheta}\Big]\notag\\
&=\frac{q_s'w}{4q}\,n\sin n\xi\,(\psi-\psi_s)\Big[q_s'-\frac{4q_s\tilde\psi}{w^2}\Big]=0 ,\label{eq:jump-dS0}
\end{align}
since $\tilde\psi=q_s'w^2/(4q_s)$ [Eq.~\eqref{eq:island-field}]. The gradient $\partial g_e^{(0,0)}/\partial S$ does not change along the line, and Eq.~\eqref{eq:jump-eq} is integrated:
\begin{align}
g_e^{\rm lyr}(\vartheta)&=g_e^{\rm lyr}(\vartheta_a)-\delta S(\vartheta)\,\frac{\partial g_e^{(0,0)}}{\partial S},\notag\\
\delta S(\vartheta)&=\int_{\vartheta_a}^{\vartheta}\frac{qR^2}{I}(\mathbf B_2\cdot\nabla S)\,d\vartheta' .\label{eq:jump-int}
\end{align}
The integral is taken along the line~\eqref{eq:jump-line}. The quantity $\delta S$ is the displacement of a field line of the total field across the contours of $S$, to first order in the amplitude of the layer field.

For one harmonic of the layer field Eqs.~\eqref{eq:B2gradOm} and~\eqref{eq:jump-S} give
\begin{align}
\frac{qR^2}{I}(\mathbf B_2\cdot\nabla S)&=\frac{q_s'w}{4q}\,\frac{4x}{w}\,m_i\frac{R^2B_0}{I}A_iG_i\sin\zeta_i\notag\\
&=q_s'x\,\ell_i\,\frac{R^2B_0}{I}A_iG_i\sin\zeta_i ,\label{eq:jump-src}
\end{align}
where we have used $m_i=\ell_iq$, which holds at the resonance~\eqref{eq:resonance}. By Eq.~\eqref{eq:jump-line} $d\vartheta=d\xi/(q_s'wx)$, so $x$ cancels. The envelope $G_i(\Omega)$ is constant on the line and is taken out of the integral:
\begin{align}
\delta S&=\frac{\ell_iA_iG_i(\Omega)}{w}\int\frac{R^2B_0}{I}\sin\zeta_i\,d\xi,\notag\\
\zeta_i&=\ell_i\xi-N_i\vartheta(\xi)+\alpha_i .\label{eq:jump-xi}
\end{align}
The phase $\zeta_i$ is fast because $\ell_i\sim1/\Delta$. On the contour $2x^2-\cos n\xi=\Omega$ we have $dx/d\xi=-n\sin n\xi/(4x)$, and the derivatives of the phase are
\begin{align}
\frac{d\zeta_i}{d\xi}&=\ell_i-\frac{N_i}{q_s'wx},\notag\\
\frac{d^2\zeta_i}{d\xi^2}&=\frac{N_i}{q_s'wx^2}\,\frac{dx}{d\xi}=-\frac{N_i\,n\sin n\xi}{4q_s'wx^3} .\label{eq:jump-phase}
\end{align}
The first derivative vanishes at the resonance,
\begin{equation}
x_*=\frac{N_i}{\ell_iq_s'w},\qquad \cos n\xi_*=2x_*^2-\Omega .\label{eq:jump-res}
\end{equation}
If $|2x_*^2-\Omega|<1$, there are two such points in one period of $\xi$, $\xi=\pm\xi_*$. Near each of them $\zeta_i\approx\zeta_{i*}+\frac12(d^2\zeta_i/d\xi^2)_*(\xi\mp\xi_*)^2$, and the integral in~\eqref{eq:jump-xi} is taken by the method of stationary phase. With $R^2B_0/I\approx R$ the displacement in one passage is
\begin{align}
\delta S&=\delta S_i\,\sin\Big(\zeta_{i*}\pm\frac\pi4\Big),\notag\\
\delta S_i&=\frac{\ell_iRA_iG_i(\Omega)}{w}\Big(\frac{2\pi}{|d^2\zeta_i/d\xi^2|_*}\Big)^{1/2}\notag\\
&=\frac{RA_i}{w}\,G_i(\Omega)\,\frac{2|N_i|}{q_s'w}\Big(\frac{2\pi}{\ell_i\,n|\sin n\xi_*|}\Big)^{1/2} .\label{eq:jump}
\end{align}
The sign in front of $\pi/4$ is the sign of $(d^2\zeta_i/d\xi^2)_*$. The last line follows after substituting $x_*$ from~\eqref{eq:jump-res} into~\eqref{eq:jump-phase}. By~\eqref{eq:jump-int} the response changes in one passage by $-\delta S\,\partial g_e^{(0,0)}/\partial S$. Outside the resonance the phase is fast and the contributions to the integral cancel.

\subsubsection{Trapped electrons}\label{sec:trapped}

For $\lambda>\lambda_c$ an electron oscillates between the bounce points $\pm\vartheta_b$, defined by $\lambda B_0(\vartheta_b)=1$. It passes every $\vartheta$ twice, once with each sign of $\Vpar$, and its response is not periodic in $\vartheta$. The expansion~\eqref{eq:exp} relies on this periodicity. For trapped electrons we expand $g_e^\lyr$ in the harmonics of the bounce motion instead, similar to what has been done in Ref.\onlinecite{park2010}.

We write $\Vpar=\sigma|\Vpar|$ in Eq.~\eqref{eq:resp-p}. In the three brackets of its left-hand side three terms do not contain $\Vpar$. Together they are the derivative along the field line of the island:
\begin{align}
\frac1q\frac{dg_e^{\rm lyr}}{d\vartheta}\equiv{}&\frac1q\frac{\partial g_e^{\rm lyr}}{\partial\vartheta}\Big|_{p_\varphi,\xi}
+\frac{R^2}{I}(\mathbf B_1\cdot\nabla p_\varphi)\,\frac{\partial g_e^{\rm lyr}}{\partial p_\varphi}\notag\\
&+\frac{q_s'}{q}\,p_\varphi\,\frac{\partial g_e^{\rm lyr}}{\partial\xi} .\label{eq:tr-line}
\end{align}
On this line $d\pphi/d\vartheta=(qR^2/I)(\mathbf B_1\cdot\nabla\pphi)$, which to leading order is $-nq_s\tilde\psi\sin n\xi$, and $d\xi/d\vartheta=q_s'\pphi$. The other terms of the three brackets contain $\Vpar$ or $1/\Vpar$. They are the magnetic and electric drifts, and they change sign with $\sigma$ [Eq.~\eqref{eq:tr-two}].

In the island theory the last two terms of~\eqref{eq:tr-line} drop out for trapped particles. There $g_j^{(0)}$ is the same for the two signs and does not depend on $\vartheta$, and the average~\eqref{eq:D224} of a term without $\sigma$ vanishes; this is the factor $\Theta(\lambda_c-\lambda)$ in Eq.~\eqref{eq:D220}. The response does depend on $\vartheta$. At fixed $\pphi$ and $\xi$ the phase $\zeta_i$ of the source changes with $\vartheta$ at the rate $-N_i$. Along the line~\eqref{eq:tr-line} it changes at the rate $\ell_iq_s'\pphi-N_i$, and vanishes at the resonance~\eqref{eq:resonance}. We therefore take the average~\eqref{eq:D224} for $\lambda>\lambda_c$ along this line. The line is specified by the values of $\pphi$ and $\xi$ at $\vartheta=0$.

To leading order $d\vartheta/dt=d\mathbf{r}/dt\cdot\nabla\vartheta=\left(V_\parallel/B_0\right) \mathbf{B}_0\cdot\nabla\vartheta$. Then the time along the line is $dt=(qR^2B_0/I\Vpar)\,d\vartheta$. We define the bounce phase for $\sigma=+1$ and for $\sigma=-1$:
\begin{align}
\chi_+(\vartheta)&=\pi\int_{-\vartheta_b}^{\vartheta}\frac{R^2B_0}{I|V_\parallel|}\,d\vartheta'\Big/
\int_{-\vartheta_b}^{\vartheta_b}\frac{R^2B_0}{I|V_\parallel|}\,d\vartheta',\notag\\
\chi_-(\vartheta)&=2\pi-\chi_+(\vartheta) .\label{eq:tr-phase}
\end{align}
It increases uniformly in time, from $0$ to $\pi$ on the way from $-\vartheta_b$ to $\vartheta_b$ and from $\pi$ to $2\pi$ on the way back (for $I>0$, $q>0$ the angle $\vartheta$ increases along the orbit when $\sigma=+1$). For both signs $d\chi/d\vartheta=(R^2B_0/I\Vpar)/(2\langle R^2B_0/I\Vpar\rangle_\vartheta^{\pphi})$. As in Ref.~\onlinecite{dud21}, the distribution function of trapped particles is continuous at each bounce point, $g_e^\lyr(\pm\vartheta_b;\sigma=+1)=g_e^\lyr(\pm\vartheta_b;\sigma=-1)$. The response is therefore a periodic function of $\chi$. For every integer $k$ we define its amplitude, and the Fourier series gives the expansion:
\begin{align}
\bar g_k^{\,\rm b}&\equiv\Big\langle\frac{R^2B_0}{IV_\parallel}\,e^{ik\chi}g_e^{\rm lyr}\Big\rangle_\vartheta^{p_\varphi}\Big/
\Big\langle\frac{R^2B_0}{IV_\parallel}\Big\rangle_\vartheta^{p_\varphi},\notag\\
g_e^{\rm lyr}&=\sum_{k=-\infty}^{\infty}\bar g_k^{\,\rm b}\,e^{-ik\chi} .\label{eq:tr-harm}
\end{align}
Here and below $\langle\dots\rangle_\vartheta^{\pphi}$ is the trapped average~\eqref{eq:D224} taken along the line~\eqref{eq:tr-line}, and $\chi$ stands for $\chi_+$ or $\chi_-$ according to the sign. The factor $R^2B_0/(I\Vpar)$ turns the integral over $\vartheta$ into an integral over $\chi$, so the first line of~\eqref{eq:tr-harm} is $(2\pi)^{-1}\oint e^{ik\chi}g_e^\lyr\,d\chi$. The weight $e^{ik\chi}$ plays the role of $e^{i(\Lambda_j+k\vartheta)}$ in~\eqref{eq:Lambda}. The amplitudes $\bar g_k^{\,\rm b}$ do not depend on $\sigma$ or on $\vartheta$, and $\bar g_0^{\,\rm b}$ is the bounce-averaged response. Since $\chi_-=2\pi-\chi_+$, the sum and the difference of the responses $g_{e,\pm}^\lyr$ for $\sigma=\pm1$ at the same $\vartheta$ are
\begin{align}
g_{e,+}^{\rm lyr}+g_{e,-}^{\rm lyr}&=2\sum_k\bar g_k^{\,\rm b}\cos(k\chi_+),\notag\\
g_{e,+}^{\rm lyr}-g_{e,-}^{\rm lyr}&=-2i\sum_{k\neq0}\bar g_k^{\,\rm b}\sin(k\chi_+) .\label{eq:tr-legs}
\end{align}

We multiply Eq.~\eqref{eq:resp-p} by $e^{ik\chi}$ and apply the average. The term~\eqref{eq:tr-line} is integrated by parts. The boundary terms cancel because of the continuity at the bounce points, and
\begin{equation}
\Big\langle e^{ik\chi}\,\frac1q\frac{dg_e^{\rm lyr}}{d\vartheta}\Big\rangle_\vartheta^{p_\varphi}=-\frac{ik}{2q}\,\bar g_k^{\,\rm b} .\label{eq:tr-stream}
\end{equation}
The equation for the harmonic $k$ is then
\begin{align}
&-\frac{ik}{2q}\,\bar g_k^{\,\rm b}
+\Big\langle e^{ik\chi}\big(\omega_D-\omega_{E,\xi}+\tilde k_e\big)\frac{\partial g_e^{\rm lyr}}{\partial\xi}\Big\rangle_\vartheta^{p_\varphi}\notag\\
&+\Big\langle e^{ik\chi}\frac{R^2B_0}{IV_\parallel}\frac{\partial\Phi_0}{\partial\xi}\,\frac{\partial g_e^{\rm lyr}}{\partial p_\varphi}\Big\rangle_\vartheta^{p_\varphi}\notag\\
&-\frac{eZ_e}{m_eqV}\Big\langle e^{ik\chi}\frac{\partial\Phi_0}{\partial\vartheta}\Big|_{p_\varphi,\xi}\Big(\partial_V-\frac{2\lambda}{V}\partial_\lambda\Big)g_e^{\rm lyr}\Big\rangle_\vartheta^{p_\varphi}\notag\\
&=\Big\langle e^{ik\chi}\frac{R^2B_0}{IV_\parallel}C_e\big(g_e^{\rm lyr}\big)\Big\rangle_\vartheta^{p_\varphi}
-\big\langle e^{ik\chi}\,(\text{source }\eqref{eq:source})\big\rangle_\vartheta^{p_\varphi} .\label{eq:tr-row}
\end{align}
Here $\omega_D-\omega_{E,\xi}+\tilde k_e$ is the third bracket of~\eqref{eq:resp-p} without $(q_s'/q)\pphi$, with $\tilde k_e$ from~\eqref{eq:ktilde}. The two drift terms of the first bracket are small and have been omitted (Appendix~\ref{app:trapped}). When $k\neq0$, the first term of~\eqref{eq:tr-row} is the largest on LHS under the conditions~\eqref{eq:sc-cond-tr}. The terms $k\neq0$ and the term $k=0$ are therefore treated differently, just like for passing electrons.

When a term $X$ doesn't depend on $\sigma$ its bounce expansion $\langle e^{ik\chi}X\rangle_\vartheta^{\pphi}=(i/2\pi)\int_{-\vartheta_b}^{\vartheta_b}\sin(k\chi_+)\,X\,d\vartheta$. The magnetic part of the source is such a term when the banana width is small compared with the width of the layer. Without the drifts and the collisions $\bar g_k^{\,\rm b}$ with $k\neq0$ is a sum of contributions from the source and from the harmonic $k=0$. The magnetic part of the source contributes
\begin{align}
&\frac{1}{\pi k}\int_{-\vartheta_b}^{\vartheta_b}\sin(k\chi_+)\,\frac{qR^2}{I}(\mathbf B_2\cdot\nabla S)\notag\\
&\times\frac{\partial g_e^{(0,0)}}{\partial S}\,d\vartheta,\qquad k\neq0 .\label{eq:tr-side}
\end{align}
These are the Fourier coefficients of the function
\begin{equation}
-\int_{-\vartheta_b}^{\vartheta}\frac{qR^2}{I}(\mathbf B_2\cdot\nabla S)\,\frac{\partial g_e^{(0,0)}}{\partial S}\,d\vartheta' ,\label{eq:tr-local}
\end{equation}
which is the same for both signs. It is the part of the difference $g_e^{\rm lyr}(\vartheta)-g_e^{\rm lyr}(-\vartheta_b)$ that is due to the magnetic source; the whole difference is given by Eq.~\eqref{eq:tr-endpoint}. This part is the displacement of the field line across the contours of $S$ by the layer field between the bounce point and $\vartheta$, multiplied by the gradient of the background, as in Eq.~\eqref{eq:pe-side}. On the way back the displacement is undone, and it does not accumulate from one bounce to the next. For $\lambda>\lambda_c$ the factor of $\cos\xi$ in Eq.~\eqref{eq:D236} is zero, so $S$ is not proportional to $\Omega$. The product $\mathbf B_2\cdot\nabla S$ is then to leading order the radial projection of the layer field, in which the terms with $G_i'$ do not cancel (see the end of Sec.~\ref{sec:curl}). The contributions driven by $\Phi^\lyr$ and by the harmonic $k=0$ are given in Appendix~\ref{app:trapped}.

For the $k=0$ component the first term of~\eqref{eq:tr-row} vanishes. We substitute the expansion~\eqref{eq:tr-harm}. Acting on $\bar g_0^{\,\rm b}$, the drift terms give the frequencies~\eqref{eq:D221}, the velocity term reduces to endpoint differences that vanish over a complete orbit (as in Appendix~\ref{app:island}), and the scattering term of~\eqref{eq:coll-op} gives the collision operator of the island equation. The momentum conservation term of~\eqref{eq:coll-op} does not contain $\sigma$ after multiplication by $R^2B_0/(I\Vpar)$ and drops out after bounce averaging. The result is
\begin{align}
&(\omega_D-\omega_{E,\xi})\frac{\partial\bar g_0^{\,\rm b}}{\partial\xi}+\omega_{E,r}\frac{\partial\bar g_0^{\,\rm b}}{\partial p_\varphi}\notag\\
&-\frac{2(\nu_{ee}+\nu_{ei})}{V}\frac{\partial}{\partial\lambda}\Big[\lambda\Big\langle\sigma\frac{R^2}{I}(1-\lambda B_0)^{1/2}\Big\rangle_\vartheta^{p_\varphi}\frac{\partial\bar g_0^{\,\rm b}}{\partial\lambda}\Big]\notag\\
&=\omega_{E,\xi}[\Phi^{\rm lyr}]\frac{\partial g_e^{(0,0)}}{\partial\xi}-\omega_{E,r}[\Phi^{\rm lyr}]\frac{\partial g_e^{(0,0)}}{\partial p_\varphi}\notag\\
&\quad+(\text{terms }\eqref{eq:tr-rest}) .\label{eq:tr-main}
\end{align}
Here $\langle\sigma(R^2/I)(1-\lambda B_0)^{1/2}\rangle_\vartheta^{\pphi}=(2\pi)^{-1}\int_{-\vartheta_b}^{\vartheta_b}(R^2/I)(1-\lambda B_0)^{1/2}\,d\vartheta$, and the derivatives of $\bar g_0^{\,\rm b}$ are taken with respect to the values of $\pphi$ and $\xi$ at $\vartheta=0$. The left-hand side is that of the island Eq.~\eqref{eq:D220} for $\lambda>\lambda_c$ [Eq.~(14) of Ref.~\onlinecite{dud21} with the trapped-particle average of its Eq.~(16)]. On the right, $\omega_{E,\xi}[\Phi^\lyr]$ and $\omega_{E,r}[\Phi^\lyr]$ are the frequencies~\eqref{eq:D221} with $\Phi^\lyr$ in place of $\Phi$; these two terms are the electric drift in the layer potential. The magnetic part of the source does not contain $\sigma$, and for a $\sqrt{2\varepsilon}\,\rho_{\vartheta e}\to0$ it drops out. The terms~\eqref{eq:tr-rest} are the drift and collision terms acting on the harmonics $k\neq0$, the difference of the magnetic source between the two signs, and the work of the magnetic drift in $\Phi^\lyr$. With the harmonics $k\neq0$ taken from~\eqref{eq:tr-endpoint} they are expressed through the layer field and $\Phi^\lyr$. The part of these harmonics that is proportional to $\bar g_0^{\,\rm b}$ [Eq.~\eqref{eq:tr-energy}] would add to the left-hand side terms of relative order $e\Phi_0/(2\varepsilon T_e)$, and it is not kept.

Equations~\eqref{eq:tr-side} and~\eqref{eq:tr-main} hold under the conditions~\eqref{eq:sc-cond-tr}: the $\sqrt{2\varepsilon}\,\rho_{\vartheta e}$ is small compared to the width of the layer, the bounce frequency is large compared to the rate of scattering out of the trapped range, and the change of $e\Phi_0$ along the orbit is small compared to the parallel energy of a trapped electron. With the fast phase, $\bar g_0^{\,\rm b}\propto\exp(i\ell_i\xi)$, the first term of~\eqref{eq:tr-main} is $i\ell_i(\omega_D-\omega_{E,\xi})\,\bar g_0^{\,\rm b}$, which is the precession of the fast phase. If the scattering is faster than this precession, the collision operator dominates the left-hand side: the response is smoothed over the trapped range of $\lambda$, and its level is set by matching to the passing response at $\lambda_c$. In the opposite case $\bar g_0^{\,\rm b}$ is the right-hand side divided by $i\ell_i(\omega_D-\omega_{E,\xi})$. We have not solved Eq.~\eqref{eq:tr-main}, and the matching at $\lambda_c$ has not been carried out.

For the island Eq.~\eqref{eq:isl-lyr} the result is the following. The coefficients of the product $(qR^2/I)\,\mathbf B_2\cdot\nabla g_e^\lyr$ do not contain $\sigma$, so for $\lambda>\lambda_c$ the average~\eqref{eq:D224} acts on the difference of the responses for the two signs. By~\eqref{eq:tr-legs} the harmonic $k=0$ does not enter it, and by~\eqref{eq:tr-endpoint} the response is to leading order the same for the two signs:
\begin{align}
&\Big\langle\frac{qR^2}{I}\,\mathbf B_2\cdot\nabla g_e^{\rm lyr}\Big\rangle_\vartheta^{p_\varphi}\notag\\
&=\frac1{4\pi}\int_{-\vartheta_b}^{\vartheta_b}\frac{qR^2}{I}\,\mathbf B_2\cdot\nabla\big(g_{e,+}^{\rm lyr}-g_{e,-}^{\rm lyr}\big)\,d\vartheta\simeq0 .\label{eq:tr-avg}
\end{align}
The average is zero to leading order in $\rho_{\vartheta e}$. The drift and collision terms for the $k\neq0$ case are small under the conditions~\eqref{eq:sc-cond-tr}. The products with $\Phi^\lyr$ contain $1/\Vpar$. They act on the sum of the responses, where the harmonic $k=0$ enters, and they do not vanish. At the same time trapped particles contribute to the local density change since there the parts of the distribution function for different $\sigma$ come as a sum.

\section{The layer term in the island equation}\label{sec:second}
In order to get a closed set of equations we need to modify our island equation to include layer contribution. Since $\vartheta$ average zeroes out all linear layer related terms, the response $g_j^\lyr$ itself does not enter the island equation. What enters is the product of the layer field and the response. It appears in the equation of second order in the amplitude of secondary perturbation $a_L$.

The second-order equation has the same structure as~\eqref{eq:first-a}--\eqref{eq:first-c} (Sec.~\ref{sec:first}). It contains three groups of terms:
\begin{itemize}
\item the island operator (group~\eqref{eq:first-a} and the first line of~\eqref{eq:first-c}) acting on $g_{j,2}$;
\item the first-order change of the coefficients (group~\eqref{eq:first-b} and the second line of~\eqref{eq:first-c}) acting on $g_{j,1}$;
\item coefficients of  the second-order acting on $g_{j,0}$.
\end{itemize}

After multiplication by $a_L^2$ and the same omission of small terms as in Sec.~\ref{sec:kept}, the second group gives the  product $\frac{qR^2}{I}\,\mathbf B_2\cdot\nabla g_j^{\rm lyr}$ and similar products with $\Phi^\lyr$ (the electric drift and the velocity term). Only the change of $g_j^{\rm lyr}$ along the $\mathbf B_2$ is left below. Only the $\vartheta$ averaged part of $\Phi_2$ enters the equation and is being added to the total potential $\Phi$ in the $\omega_E$ and $S$ terms.

The second-order equation is treated in the same way as the island equation: transition to $\pphi$ (Sec.~\ref{sec:pphi}), division by $q$ and the ordinary average~\eqref{eq:D224}, without the phase. The island operator acting on $g_{j,2}$ gives the left-hand side of~\eqref{eq:D220} acting on the $\vartheta$-averaged part of $g_{j,2}$; the term with $\partial/\partial\vartheta$ vanishes by periodicity. Since the equation~\eqref{eq:D220} is linear, we add the averaged equations of zeroth and second order. Therefore, for the sum
\begin{equation}
g_j^{\rm isl}\equiv g_{j,0}+a_L^2\,\big\langle g_{j,2}\big\rangle_\vartheta^{p_\varphi}\label{eq:gisl}
\end{equation}
we obtain
\begin{align}
&\Big[\frac{q_s'}{q}p_\varphi\,\Theta(\lambda_c-\lambda)+\omega_D-\omega_{E,\xi}\Big]\frac{\partial g_j^{\rm isl}}{\partial\xi}\Big|_{p_\varphi}\notag\\
&\quad+\Big[\frac{R^2}{I}\langle\mathbf B_1\cdot\nabla p_\varphi\rangle_\vartheta^{p_\varphi}+\omega_{E,r}\Big]\frac{\partial g_j^{\rm isl}}{\partial p_\varphi}\notag\\
&=\Big\langle\frac{R^2B}{IV_\parallel}C_j\big(g_j^{\rm isl}\big)\Big\rangle_\vartheta^{p_\varphi}-\frac1q\Big\langle\frac{qR^2}{I}\,\mathbf B_2\cdot\nabla g_j^{\rm lyr}\Big\rangle_\vartheta^{p_\varphi} .\label{eq:isl-lyr}
\end{align}
This is the island Eq.~\eqref{eq:D220} with one new term on the right-hand side.

\section{Ions and quasineutrality}\label{sec:ions}\label{sec:qn}

We assume that the layer is thin enough so that ions don't see the magnetic structure of the layer and that it only acts on the ions through the potential $\Phi^\lyr$. The ion response to the layer is then the adiabatic part of~\eqref{eq:fM}, $-(eZ_i\Phi^\lyr/T_i)f_i^M$, and
\begin{equation}
g_i^{\rm lyr}=0 .\label{eq:ion-zero}
\end{equation}
The electron Larmor radius is small compared with the width of the layer, while the ion Larmor radius is comparable with it or larger [Eqs.~\eqref{eq:sc-len-e} and~\eqref{eq:sc-len-i}]:
\begin{equation}
4x\,\frac{\varepsilon}{q}\,\rhoth{e}\ll\sigma_\Omega\lesssim4x\,\frac{\varepsilon}{q}\,\rhoth{i} .\label{eq:ion-ord}
\end{equation}
An ion spends only a part of its orbit inside the layer, and the layer field averaged over the orbit is reduced. The non-adiabatic response of the ions is therefore neglected. The layer field is static in the frame of the island, so the total energy of an ion is conserved, and the adiabatic response holds for any orbit width. We therefore consider only the adiabatic response of the ions to the layer.

The potential is determined by quasineutrality, $\sum_jZ_j\int f_j\,d\mathbf V=0$. For electrons and one ion species with $Z_in_i=n_e$, Eq.~\eqref{eq:fM} gives
\begin{equation}
\frac{e\Phi}{T_e}\Big(1+\frac{Z_iT_e}{T_i}\Big)n_e=Z_i\,\delta n_i-\delta n_e ,\label{eq:qn-full}
\end{equation}
where $n_j$ and $T_j$ are taken at the rational surface and $\delta n_j$ is the density of $g_j$ at a fixed position $(\psi,\xi,\vartheta)$,
\begin{equation}
\delta n_j=\pi B_0\sum_\sigma\int_0^\infty V^2dV\int_0^{1/B_0}\frac{g_j\,d\lambda}{(1-\lambda B_0)^{1/2}} .\label{eq:qn-dens}
\end{equation}
For $Z_i=1$ and $T_i=T_e$ this is Eq.~(18) of Ref.~\onlinecite{dud21}. Equation~\eqref{eq:qn-full} is linear in $\Phi$ and $g_j$ and holds at every order of the expansion~\eqref{eq:amp-exp}. At zeroth order it is the condition of the island theory. At first order $\delta n_i^\lyr=0$, and
\begin{equation}
\frac{e\Phi^{\rm lyr}}{T_e}=-\frac{1}{1+Z_iT_e/T_i}\,\frac{\delta n_e^{\rm lyr}}{n_e} .\label{eq:phi-lyr}
\end{equation}
The layer potential is determined by the electron response alone. With the expansions~\eqref{eq:exp} and~\eqref{eq:tr-harm}
\begin{align}
\delta n_e^{\rm lyr}={}&\pi B_0\int_0^\infty V^2dV\Big[\sum_\sigma\int_0^{\lambda_c}\sum_k\frac{\bar g_k\,e^{-i(\Lambda_e+k\vartheta)}}{(1-\lambda B_0)^{1/2}}\,d\lambda\notag\\
&+2\int_{\lambda_c}^{1/B_0}\sum_k\frac{\bar g_k^{\,\rm b}\cos(k\chi_+)}{(1-\lambda B_0)^{1/2}}\,d\lambda\Big] ,\label{eq:dn-lyr}
\end{align}
where the passing amplitudes are taken at the values of $\pphi$ and $\xi$ at the position $(\psi,\xi,\vartheta)$. The trapped amplitudes are constant along the characteristic, which for a small $\rho_{\vartheta e}$ is the field line~\eqref{eq:tr-line}, and are taken on the characteristic that passes through this position. The second line is the sum of the trapped responses for the two signs of $\Vpar$. Equation~\eqref{eq:dn-lyr} is written for one harmonic $i$ of the layer field. The sum over $i$ and the real part are taken as in Eq.~\eqref{eq:fin-g}.

\section{Discussion}\label{sec:discussion}

\subsection{System of equations}\label{sec:final-system}

We collect the equations in the order in which they are used. The unknowns are the distribution functions $g_i^{\rm isl}$ and $g_e^{\rm isl}$, the response of the electrons $g_e^\lyr$ and the potentials $\Phi$ and $\Phi^\lyr$. In the source~\eqref{eq:source} and in the coefficients of the response equations we use $g_e^{\rm isl}$ and $\Phi$ in place of $g_e^{(0,0)}$ and $\Phi_0$. The two differ by the second-order term of Eq.~\eqref{eq:gisl}, and this term is not small once the layer term in Eq.~\eqref{eq:isl-lyr} is comparable with the collision term.

\textit{Passing electrons.} For every harmonic $i$ of the layer field the amplitude $\bar g_0$ is the solution of Eq.~\eqref{eq:pe-main}. For the amplitudes $\bar g_{\pm1}$ only the contribution~\eqref{eq:pe-side} is kept.

\textit{Trapped electrons.} The amplitude $\bar g_0^{\,\rm b}$ is the solution of Eq.~\eqref{eq:tr-main}. The amplitudes $\bar g_k^{\,\rm b}$ with $k\neq0$ follow from Eq.~\eqref{eq:tr-coupled}, to leading order they are the sum of the contributions~\eqref{eq:tr-srcpart} and~\eqref{eq:tr-energy}.

\textit{Response.} The response is assembled from the amplitudes by the inverse Fourier transform, Eqs.~\eqref{eq:exp} and~\eqref{eq:tr-harm}:
\begin{align}
g_e^{\rm lyr}&=\mathrm{Re}\sum_i\sum_k
\begin{cases}
\bar g_k\,e^{-i(\Lambda_e+k\vartheta)}, & \lambda<\lambda_c\\[1ex]
\bar g_k^{\,\rm b}\,e^{-ik\chi}, & \lambda>\lambda_c
\end{cases} ,\notag\\
g_i^{\rm lyr}&=0 .\label{eq:fin-g}
\end{align}
The amplitudes and the phase $\Lambda_e$ belong to the harmonic $i$. The response equations are linear with real coefficients. In the source we therefore replace $\cos\zeta_i$ of Eq.~\eqref{eq:layer-field} by $\exp(i\zeta_i)$ and take the real part in~\eqref{eq:fin-g}. The two lines of~\eqref{eq:fin-g} for $g_e^\lyr$ have to agree at $\lambda=\lambda_c$.

\textit{Island.} We assume that the layer term in Eq.~\eqref{eq:isl-lyr} is of the order of the collision term. Then, as in Ref.~\onlinecite{dud21}, $g_j^{\rm isl}$ is constant on a contour of $S$ to leading order in $\delta_j$. At the next order Eq.~\eqref{eq:isl-lyr} is divided by $A$ and averaged over $\xi$ along the contour, and this gives the dependence on $S$ and $\lambda$:
\begin{equation}
\Big\langle\frac{\hat C_j}{A}\Big\rangle_\xi^S g_j^{\rm isl}
=\Big\langle\frac1A\Big\langle\frac{R^2}{I}\,\mathbf B_2\cdot\nabla g_j^{\rm lyr}\Big\rangle_\vartheta^{p_\varphi}\Big\rangle_\xi^S .\label{eq:fin-isl}
\end{equation}
The average $\langle\dots\rangle_\xi^S$ is defined by Eqs.~(24) and~(25) of Ref.~\onlinecite{dud21}. Without the layer Eq.~\eqref{eq:fin-isl} is Eq.~(23) of Ref.~\onlinecite{dud21}. The product on the right is calculated directly from the function~\eqref{eq:fin-g}. For trapped electrons it vanishes since $\rho_{\vartheta e}/R\ll1$, Eq.~\eqref{eq:tr-avg}. For ions the right-hand side is zero, and the layer changes $g_i^{\rm isl}$ only through $\Phi$ in $S$ and $A$.

\textit{Potentials.} The two potentials follow from quasineutrality, Eqs.~\eqref{eq:qn-full} and~\eqref{eq:phi-lyr}:
\begin{align}
\frac{e\Phi}{T_e}\Big(1+\frac{Z_iT_e}{T_i}\Big)n_e&=Z_i\,\delta n_i[g_i^{\rm isl}]-\delta n_e[g_e^{\rm isl}],\notag\\
\frac{e\Phi^{\rm lyr}}{T_e}\Big(1+\frac{Z_iT_e}{T_i}\Big)n_e&=-\delta n_e[g_e^{\rm lyr}] ,\label{eq:fin-phi}
\end{align}
where $\delta n_j[g]$ is the integral~\eqref{eq:qn-dens} of the function $g$.

The equations are solved by iterations. The first step is the solution for the island without the layer. It gives $g_j^{\rm isl}$, $\Phi$, $S$ and $A$. With these functions we solve the response equations together with the second line of~\eqref{eq:fin-phi}, because $\Phi^\lyr$ enters the source, and assemble $g_e^\lyr$. Then the right-hand side of~\eqref{eq:fin-isl} is calculated, $g_j^{\rm isl}$, $\Phi$, $S$ and $A$ are updated, and the procedure is repeated.

\subsection{Conditions of validity}\label{sec:validity}

In the response equations the layer field stands only in the source. The term $\mathbf B_2\cdot\nabla g_e^\lyr$ is of second order and is absent from them. It is small compared with the source if the gradient of the response across the contours is small compared with the gradient of $g_e^{\rm isl}$:
\begin{equation}
\Big|\frac{\partial g_e^{\rm lyr}}{\partial S}\Big|\ll\Big|\frac{\partial g_e^{\rm isl}}{\partial S}\Big| .\label{eq:valid}
\end{equation}
This is a condition on the solution and not only on the amplitude of the layer field. In one circuit of the contour a passing electron goes through the resonance, and the response receives an increment (see \ref{sec:jump}). On the contours where the increments of successive circuits have the same phase they add up, and in Eq.~\eqref{eq:pe-main} only the collisions limit the amplitude. If the collisions are rare, the balance is reached at a large response. The electron is then displaced from its contour before the collisions act, and at the next resonance it meets the layer field at a different $S$ and with a different phase. The response equation does not contain this effect, since it follows the electron along the unperturbed contour.

The restriction is strongest when the secondary chains overlap and the field lines are chaotic. Without collisions and at small orbit width the electron distribution function is constant along a field line. Neighbouring lines diverge, and the distribution function is stretched into thin filaments across the contours. Because of that $\nabla g^{lyr}_e$ grows until the collisions smooth the filaments. In this state the condition~\eqref{eq:valid} is violated even if $g_e^\lyr$ itself is small, and the expansion in the amplitude of the layer field cannot be cut at the first order. The system of Sec.~\ref{sec:final-system} can therefore be used in the chaotic layer only if the displacement in one turn around the island is small and the collisions destroy the phase of the response before the electron returns to the resonance, so that the filaments do not form. If the response grows until it is balanced by collisions over many turns, $\mathbf B_2$ has to be kept in the operator that acts on the whole distribution function.

The level at which the collisions stop the growth of the response depends on $\lambda$, $V$ and the position of the contour, and we do not know it before the equations are solved. We will therefore check these conditions in numerical simulations, by comparing the two sides of~\eqref{eq:valid} for the calculated $g_e^\lyr$ and $g_e^{\rm isl}$.

\section{Conclusions}\label{sec:conclusions}

We have extended the drift kinetic theory of Ref.~\onlinecite{dud21} to a magnetic island with a narrow chaotic layer around its separatrix. The layer field is prescribed as a sum of harmonics localised near the separatrix, static in the frame of the island, and the equations are expanded in its amplitude.

At first order the layer field acts on the gradient of the island distribution function across the contours of $S$ and drives the response $g_j^\lyr$. The average over $\vartheta$ used for an isolated island removes the terms linear in the layer field. For passing electrons we therefore average with a weight that contains the phase of the layer harmonic. The result is an equation along the same contours of $S$ as in the island theory, with one new term, which shows the detuning from the secondary resonance. In the limit of small orbit width the electron response changes by a jump each time the electron passes this resonance. The jump equals the displacement of the field line across the contours of $S$ multiplied by the gradient of the background. For trapped electrons the response is expanded in the harmonics of the bounce motion. The displacement gained on the way between the bounce points is undone on the way back, so for zero banana width the magnetic part of the source drops out of the equation for the bounce-averaged response. For the ions we have assumed that they respond to the layer only through the layer's potential. Therefore, the changes of the potential due to a chaotic layer are determined by the electron response alone.

At second order the product of the layer field and the electron response adds one term to the island equation. In an isolated island the gradient across the contours of $S$ is set by collisions. With the layer it is set by collisions and the new term together, and this is how the layer can relax the steep gradient near the separatrix. The distribution function of the ions changes only through the potential of the island. The equations for the island and for the response are solved together with quasineutrality by iterations (Sec.~\ref{sec:final-system}).

The response is calculated along the unperturbed contours, and the equations hold only while it stays small (Sec.~\ref{sec:validity}). If the displacements add up over many circuits until collisions balance them, or if chaos stretches the distribution function into thin filaments, the layer field has to be kept in the operator. Since we have not solved the equations here, the next step would be to extend and run the RDK-NTM code, with which we will check the conditions of validity. The calculated distribution functions will give the density and the parallel current near the separatrix, and from them the effect of the layer on the bootstrap drive of the island.

\begin{acknowledgments}
This material is based upon work supported by the U.S. Department of Energy, Office of Science, Office of Fusion Energy Sciences, under Awards DE-FG02-05ER54809 and DE-SC0026433.
\end{acknowledgments}

\section*{Data Availability Statement}
Data sharing is not applicable to this article as no new data were created or analyzed in this study.

\appendix

\section{Parallel motion and drift projections}\label{app:drifts}

We derive the coefficients of Eqs.~\eqref{eq:full} and~\eqref{eq:Wfull} in the island coordinates of Sec.~\ref{sec:dke}.

\subsection{Parallel motion}

For a function $u(\psi,\vartheta,\xi)$ at fixed $(\mu,V)$,
\begin{align}
\nabla u&=\frac{\partial u}{\partial\psi}\nabla\psi+\frac{\partial u}{\partial\vartheta}\nabla\vartheta+\frac{\partial u}{\partial\xi}\nabla\xi,\notag\\
\mathbf B_0\cdot\nabla\psi&=0,\qquad
\mathbf B_0\cdot\nabla\vartheta=\frac{I}{qR^2},\notag\\
\mathbf B_0\cdot\nabla\xi&=\frac{I}{qR^2}(q-q_s) .\label{eq:chain}
\end{align}
With~\eqref{eq:chain}, the parallel term becomes
\begin{align}
&V_\parallel\nabla_\parallel g_j=\frac{V_\parallel}{|\mathbf B|}\Big\{\Big[\frac{I}{qR^2}+(\mathbf B_1+\mathbf B_2)\cdot\nabla\vartheta\Big]\frac{\partial g_j}{\partial\vartheta}\notag\\
&\quad+(\mathbf B_1+\mathbf B_2)\cdot\nabla\psi\,\frac{\partial g_j}{\partial\psi}\notag\\
&\quad+\Big[\frac{I}{qR^2}(q-q_s)+(\mathbf B_1+\mathbf B_2)\cdot\nabla\xi\Big]\frac{\partial g_j}{\partial\xi}\Big\} .\label{eq:par}
\end{align}

\subsection{Geometric factors in the drift velocities}

For any scalar $u$, the magnetic and $\mathbf E\times\mathbf B$ drifts evaluated with the equilibrium field give
\begin{align}
\mathbf V_b\cdot\nabla u&=-\Big[V_\parallel\mathbf b_0\times\nabla\Big(\frac{V_\parallel}{\omega_{cj}}\Big)\Big]\cdot\nabla u\notag\\
&=\frac{V_\parallel}{B_0}\,[\mathbf B_0\times\nabla u]\cdot\nabla\Big(\frac{V_\parallel}{\omega_{cj}}\Big),\notag\\
\mathbf V_E\cdot\nabla u&=\frac{\mathbf E\times\mathbf B}{B^2}\cdot\nabla u\notag\\
&\simeq-\frac{1}{B_0^2}\,[\mathbf B_0\times\nabla u]\cdot\nabla\Phi .\label{eq:drifts}
\end{align}
Both projections in Eq.~\eqref{eq:drifts} involve the products $[\mathbf B_0\times\nabla u]\cdot\nabla v$, where $u$ and $v$ are any two of the coordinates $\psi$, $\vartheta$, $\xi$. With the field~\eqref{eq:B0} and $\xi=\varphi-q_s\vartheta$, $q_s=m/n$, the cross products of $\mathbf B_0$ with the coordinate gradients are
\begin{align}
\mathbf B_0\times\nabla\vartheta&=I\vartheta'\mathbf B_0-\vartheta'R^2B_0^2\nabla\varphi-\frac{B_\varphi^2}{qR^2B_\vartheta^2}\nabla\psi,\notag\\
\mathbf B_0\times\nabla\psi&=I\mathbf B_0-R^2B_0^2\nabla\varphi,\notag\\
\mathbf B_0\times\nabla\xi&=\frac1{R^2}\Big(1+\frac mn\,\frac{B_\varphi^2}{qB_\vartheta^2}\Big)\nabla\psi-\frac{m}{n}I\vartheta'\mathbf B_0\notag\\
&\quad+\frac mn\vartheta'R^2B_0^2\nabla\varphi .\label{eq:crossprod}
\end{align}
The scalar products of the gradients are
\begin{align}
&\nabla\varphi\cdot\nabla\psi=\nabla\varphi\cdot\nabla\vartheta=0,\qquad\nabla\varphi\cdot\nabla\xi=\frac1{R^2},\notag\\
&|\nabla\psi|^2=R^2B_\vartheta^2,\qquad\nabla\psi\cdot\nabla\vartheta=\vartheta'R^2B_\vartheta^2,\notag\\
&\nabla\psi\cdot\nabla\xi=-q_s\vartheta'R^2B_\vartheta^2 .\label{eq:metric}
\end{align}
The expression for $\mathbf B_0\times\nabla\psi$ follows from the vector identity $(\mathbf a\times\mathbf b)\times\mathbf c=\mathbf b(\mathbf a\cdot\mathbf c)-\mathbf a(\mathbf b\cdot\mathbf c)$ and from $R^2B_0^2=I^2+R^2B_\vartheta^2$. The expression for $\mathbf B_0\times\nabla\vartheta$ is obtained in the same way with the decomposition $\nabla\varphi\times\nabla\vartheta=\vartheta'(\mathbf B_0-I\nabla\varphi)-[I/(qR^4B_\vartheta^2)]\nabla\psi$. The expression for $\mathbf B_0\times\nabla\xi$ is the combination $\mathbf B_0\times\nabla\varphi-q_s\mathbf B_0\times\nabla\vartheta$ with $\mathbf B_0\times\nabla\varphi=\nabla\psi/R^2$.

We multiply each of the three vectors in~\eqref{eq:crossprod} by each of the three gradients and use~\eqref{eq:metric} together with the projections of $\mathbf B_0$ in~\eqref{eq:chain}. For $\mathbf B_0\times\nabla\psi$ this gives
\begin{align}
{}[\mathbf B_0\times\nabla\psi]\cdot\nabla\psi&=0,\qquad
[\mathbf B_0\times\nabla\psi]\cdot\nabla\vartheta=I\,\frac{I}{qR^2}=\frac{B_\varphi^2}{q},\notag\\
[\mathbf B_0\times\nabla\psi]\cdot\nabla\xi&=\frac{B_\varphi^2}{q}(q-q_s)-B_0^2=-\Big[B_0^2+\frac{m-nq}{nq}B_\varphi^2\Big] ,\label{eq:nine-psi}
\end{align}
where $R^2B_\varphi^2=I^2$ has been used. For $\mathbf B_0\times\nabla\vartheta$,
\begin{align}
{}[\mathbf B_0\times\nabla\vartheta]\cdot\nabla\psi&=-\frac{B_\varphi^2}{qR^2B_\vartheta^2}\,R^2B_\vartheta^2=-\frac{B_\varphi^2}{q},\notag\\
[\mathbf B_0\times\nabla\vartheta]\cdot\nabla\vartheta&=0,\notag\\
[\mathbf B_0\times\nabla\vartheta]\cdot\nabla\xi&=\vartheta'\Big[B_\varphi^2\frac{q-q_s}{q}-B_0^2+\frac{q_s}{q}B_\varphi^2\Big]=-\vartheta'B_\vartheta^2 .\label{eq:nine-theta}
\end{align}
For $\mathbf B_0\times\nabla\xi$,
\begin{align}
{}[\mathbf B_0\times\nabla\xi]\cdot\nabla\psi&=B_\vartheta^2+\frac{q_s}{q}B_\varphi^2\notag\\
&=B_0^2+\frac{m-nq}{nq}B_\varphi^2,\notag\\
[\mathbf B_0\times\nabla\xi]\cdot\nabla\vartheta&=\vartheta'B_\vartheta^2+\vartheta'\frac{q_s}{q}B_\varphi^2-\vartheta'\frac{q_s}{q}B_\varphi^2\notag\\
&=\vartheta'B_\vartheta^2,\notag\\
[\mathbf B_0\times\nabla\xi]\cdot\nabla\xi&=0 .\label{eq:nine-xi}
\end{align}
The three diagonal products vanish, and the remaining six are pairwise opposite, as they must be for the triple product $[\mathbf B_0\times\nabla u]\cdot\nabla v$. For an arbitrary function $u(\psi,\vartheta,\xi)$ the nine products combine into
\begin{align}
{}[\mathbf B_0\times\nabla\psi]\cdot\nabla u&=\frac{B_\varphi^2}{q}\frac{\partial u}{\partial\vartheta}-\Big[B_0^2+\frac{m-nq}{nq}B_\varphi^2\Big]\frac{\partial u}{\partial\xi},\notag\\
[\mathbf B_0\times\nabla\vartheta]\cdot\nabla u&=-\frac{B_\varphi^2}{q}\frac{\partial u}{\partial\psi}-\vartheta'B_\vartheta^2\frac{\partial u}{\partial\xi},\notag\\
[\mathbf B_0\times\nabla\xi]\cdot\nabla u&=\Big[B_0^2+\frac{m-nq}{nq}B_\varphi^2\Big]\frac{\partial u}{\partial\psi}+\vartheta'B_\vartheta^2\frac{\partial u}{\partial\vartheta} .\label{eq:nine}
\end{align}

\subsection{Drift components and the velocity derivative}

At fixed $(\mu,V,\sigma)$ the ratio $V_\parallel/\omega_{cj}$ depends on position only through $B_0(\psi,\vartheta)$. Hence $\partial_\xi(V_\parallel/\omega_{cj})=0$. Taking $u=V_\parallel/\omega_{cj}$ in Eq.~\eqref{eq:nine} and substituting the resulting products into Eq.~\eqref{eq:drifts} gives
\begin{align}
\mathbf V_b\cdot\nabla\psi&=\frac{I^2}{qR^2}\,\frac{V_\parallel}{B_0}\,\frac{\partial}{\partial\vartheta}\Big|_\psi\Big(\frac{V_\parallel}{\omega_{cj}}\Big),\notag\\
\mathbf V_b\cdot\nabla\vartheta&=-\frac{I^2}{qR^2}\,\frac{V_\parallel}{B_0}\,\frac{\partial}{\partial\psi}\Big|_\vartheta\Big(\frac{V_\parallel}{\omega_{cj}}\Big),\notag\\
\mathbf V_b\cdot\nabla\xi&=\frac{V_\parallel}{B_0}\Big[\Big(B_0^2+\frac{m-nq}{nq}B_\varphi^2\Big)\frac{\partial}{\partial\psi}\Big|_\vartheta\Big(\frac{V_\parallel}{\omega_{cj}}\Big)\notag\\
&\qquad+\vartheta'B_\vartheta^2\frac{\partial}{\partial\vartheta}\Big|_\psi\Big(\frac{V_\parallel}{\omega_{cj}}\Big)\Big] .\label{eq:Vb}
\end{align}
For the electric drift we use $u=\Phi$ in Eq.~\eqref{eq:nine} and obtain
\begin{align}
\mathbf V_E\cdot\nabla\psi&=-\frac{B_\varphi^2}{qB_0^2}\frac{\partial\Phi}{\partial\vartheta}+\Big[1+\frac{m-nq}{nq}\frac{B_\varphi^2}{B_0^2}\Big]\frac{\partial\Phi}{\partial\xi},\notag\\
\mathbf V_E\cdot\nabla\vartheta&=\frac{B_\varphi^2}{qB_0^2}\frac{\partial\Phi}{\partial\psi}+\frac{\vartheta'B_\vartheta^2}{B_0^2}\frac{\partial\Phi}{\partial\xi},\notag\\
\mathbf V_E\cdot\nabla\xi&=-\frac{\vartheta'B_\vartheta^2}{B_0^2}\frac{\partial\Phi}{\partial\vartheta}-\Big[1+\frac{m-nq}{nq}\frac{B_\varphi^2}{B_0^2}\Big]\frac{\partial\Phi}{\partial\psi} .\label{eq:VE}
\end{align}
It follows from~\eqref{eq:VE} that $\mathbf V_E\cdot\nabla\Phi=0$. The bracket in the velocity term of~\eqref{eq:dke} is
\begin{align}
V_\parallel\nabla_\parallel\Phi+\mathbf V_b\cdot\nabla\Phi={}&\frac{V_\parallel}{|\mathbf B|}\,\mathbf B\cdot\nabla\Phi
+(\mathbf V_b\cdot\nabla\psi)\frac{\partial\Phi}{\partial\psi}\notag\\
&+(\mathbf V_b\cdot\nabla\vartheta)\frac{\partial\Phi}{\partial\vartheta}+(\mathbf V_b\cdot\nabla\xi)\frac{\partial\Phi}{\partial\xi} ,\label{eq:Phidot}
\end{align}
which is the derivative of $\Phi$ along the guiding-centre velocity.

Combining Eqs.~\eqref{eq:par}, \eqref{eq:Vb} and~\eqref{eq:VE} gives the spatial terms in Eq.~\eqref{eq:full}. Multiplying Eq.~\eqref{eq:Phidot} by $qR^2B_0/(I V_\parallel)$ gives $\mathcal W_j$ in Eq.~\eqref{eq:Wfull}.

\section{Derivation of the isolated-island equation}\label{app:island}

\subsection{Expansion in the island width}

We set $a_L=0$ in Sec.~\ref{sec:first} and use $p_\varphi$ from Eq.~\eqref{eq:pphi} as the radial coordinate. In this appendix $g_j$ and $\Phi$ denote the isolated-island solution $g_{j,0}$ and $\Phi_0$. We follow the ordering of Ref.~\onlinecite{dud21}. To first order in $\Delta$ the drift kinetic equation is
\begin{align}
&\Big\{\frac{V_\parallel}{B_0}\frac{I}{qR^2}\Big[1-I\frac{\partial}{\partial\psi}\Big|_\vartheta\Big(\frac{V_\parallel}{\omega_{cj}}\Big)\Big]+\frac{B_\varphi^2}{qB_0^2}\frac{\partial\Phi}{\partial\psi}\Big|_{\xi,\vartheta}\Big\}\frac{\partial g_j}{\partial\vartheta}\Big|_{p_\varphi,\xi,\mu,V}\notag\\
&+\Big\{\frac{V_\parallel}{B_0}(\mathbf B_1\cdot\nabla p_\varphi)+\frac{\partial\Phi}{\partial\xi}\Big|_{\psi,\vartheta}\Big\}\frac{\partial g_j}{\partial p_\varphi}\Big|_{\vartheta,\xi,\mu,V}\notag\\
&+\Big\{\frac{V_\parallel}{B_0}\Big[\frac{I}{qR^2}q_s'\Big(p_\varphi+\frac{IV_\parallel}{\omega_{cj}}\Big)+B_0^2\frac{\partial}{\partial\psi}\Big|_\vartheta\Big(\frac{V_\parallel}{\omega_{cj}}\Big)\notag\\
&\quad+\vartheta'B_\vartheta^2\frac{\partial}{\partial\vartheta}\Big|_\psi\Big(\frac{V_\parallel}{\omega_{cj}}\Big)\Big]-\frac{\partial\Phi}{\partial\psi}\Big|_{\xi,\vartheta}\Big\}\frac{\partial g_j}{\partial\xi}\Big|_{p_\varphi,\vartheta,\mu,V}\notag\\
&-\frac{eZ_j}{m_jqV}\frac{V_\parallel}{B_0}\frac{I}{R^2}\frac{\partial\Phi}{\partial\vartheta}\Big|_{p_\varphi,\xi}\frac{\partial g_j}{\partial V}\Big|_{p_\varphi,\vartheta,\xi,\mu}=C_j(g_j) .\label{eq:D216}
\end{align}
Here $\mathbf B_1\cdot\nabla\vartheta$ and $\mathbf B_1\cdot\nabla\xi$ are dropped as $O(\Delta^2)$ terms, and $m-nq$ is expanded about the rational surface. The solution is sought as a series in $\Delta$. The zeroth order of~\eqref{eq:D216} produces
\begin{align}
g_j&=\sum_\alpha g_j^{(\alpha)}\Delta^\alpha\notag\\
\frac{IV_\parallel}{qR^2B_0}\frac{\partial g_j^{(0)}}{\partial\vartheta}\Big|_{p_\varphi,\xi}&=0 ,\label{eq:D217}
\end{align}
Thus $g_j^{(0)}$ is constant along the fast orbit at fixed $p_\varphi$, $\xi$ and velocity variables. At the next order we multiply by $R^2B_0/(I V_\parallel)$ and obtain
\begin{align}
&\frac1q\frac{\partial g_j^{(1)}}{\partial\vartheta}\Big|_{p_\varphi,\xi,\lambda,V;\sigma}\notag\\
&+\Big[\frac{R^2}{I}(\mathbf B_1\cdot\nabla p_\varphi)+\frac{R^2B_0}{IV_\parallel}\frac{\partial\Phi}{\partial\xi}\Big|_{\psi,\vartheta}\Big]\frac{\partial g_j^{(0)}}{\partial p_\varphi}\Big|_{\vartheta,\xi,\lambda,V;\sigma}\notag\\
&+\Big[\frac{q_s'}{q}\Big(p_\varphi+\frac{IV_\parallel}{\omega_{cj}}\Big)+\frac{R^2B_0^2}{I}\frac{\partial}{\partial\psi}\Big|_\vartheta\Big(\frac{V_\parallel}{\omega_{cj}}\Big)\notag\\
&\quad+\frac{R^2B_\vartheta^2}{I}\vartheta'\frac{\partial}{\partial\vartheta}\Big|_\psi\Big(\frac{V_\parallel}{\omega_{cj}}\Big)\notag\\
&\quad-\frac{R^2B_0}{IV_\parallel}\frac{\partial\Phi}{\partial\psi}\Big|_{\xi,\vartheta}\Big]\frac{\partial g_j^{(0)}}{\partial\xi}\Big|_{p_\varphi,\vartheta,\lambda,V;\sigma}\notag\\
&-\frac{eZ_j}{m_jqV}\frac{\partial\Phi}{\partial\vartheta}\Big|_{p_\varphi,\xi}\frac{\partial g_j^{(0)}}{\partial V}\Big|_{p_\varphi,\xi,\vartheta,\lambda;\sigma}\notag\\
&+2\frac{eZ_j}{m_jqV^2}\frac{\partial\Phi}{\partial\vartheta}\Big|_{p_\varphi,\xi}\lambda\frac{\partial g_j^{(0)}}{\partial\lambda}\Big|_{p_\varphi,\xi,\vartheta,V;\sigma}\notag\\
&=\frac{R^2B_0}{IV_\parallel}C_j\big(g_j^{(0)}\big) .\label{eq:D219}
\end{align}

For passing particles, periodicity gives $g_j^{(1)}(\pi)=g_j^{(1)}(-\pi)$ at fixed $p_\varphi$ and $\xi$. For trapped particles, the two branches of $g_j^{(1)}$ match at each bounce point and enter Eq.~\eqref{eq:D224} with opposite signs. In both cases the first term in Eq.~\eqref{eq:D219} integrates to zero. At fixed $p_\varphi$ and $\xi$ the velocity derivatives of $g_j^{(0)}$ are independent of $\vartheta$, so the terms proportional to $\partial_\vartheta\Phi$ also reduce to endpoint differences that vanish over a complete orbit. The remaining terms give Eq.~\eqref{eq:D220} with the drift frequencies of Eq.~(15) of Ref.~\onlinecite{dud21}. The last term of $\omega_D$, which contains $\vartheta'$, is not included there and is taken from the general form, Eq.~(A1) of the same paper:
\begin{align}
\omega_D={}&\frac{q_s'}{q}\Big\langle\frac{IV_\parallel}{\omega_{cj}}\Big\rangle_\vartheta^{p_\varphi}+\frac1I\Big\langle R^2B^2\frac{\partial}{\partial\psi}\Big|_{\vartheta,\xi}\Big(\frac{V_\parallel}{\omega_{cj}}\Big)\Big\rangle_\vartheta^{p_\varphi}\notag\\
&+\frac1I\Big\langle R^2B_\vartheta^2\vartheta'\frac{\partial}{\partial\vartheta}\Big|_{\psi,\xi}\Big(\frac{V_\parallel}{\omega_{cj}}\Big)\Big\rangle_\vartheta^{p_\varphi}\notag\\
\omega_{E,\xi}={}&\frac1I\Big\langle\frac{R^2B}{V_\parallel}\frac{\partial\Phi}{\partial\psi}\Big|_{\vartheta,\xi}\Big\rangle_\vartheta^{p_\varphi}\notag\\
\omega_{E,r}={}&\frac1I\Big\langle\frac{R^2B}{V_\parallel}\frac{\partial\Phi}{\partial\xi}\Big|_{\psi,\vartheta}\Big\rangle_\vartheta^{p_\varphi} .\label{eq:D221}
\end{align}

\subsection{Normalisation and drift island contours}

For the $n=1$ island, we introduce the dimensionless variables
\begin{align}
&\hat V_\parallel=\frac{V_\parallel}{V_{Tj}},\quad\hat V=\frac{V}{V_{Tj}},\quad\hat L_q^{-1}=\frac{q_s'}{q}\psi_s,\quad\hat L_B^{-1}=\frac{\psi_s}{B}\frac{\partial B}{\partial\psi}\notag\\
&\hat w=\frac{w}{\psi_s},\quad\hat\psi=\frac{\psi}{w},\quad\hat\Phi=\frac{eZ_j\Phi}{T_j(\psi_s)},\quad\hat p_\varphi=x-\hat\rho_{\vartheta j}\hat V_\parallel .\label{eq:D231}
\end{align}
Here $x=(\psi-\psi_s)/w$, so that $\hat p_\varphi=p_\varphi/w$. In this notation $\omega_D=-\hat\rho_{\vartheta j}\hat\omega_D$, where
\begin{equation}
\hat\omega_D=-\frac{\hat w}{\hat L_q}\big\langle\hat V_\parallel\big\rangle_\vartheta^{p_\varphi}+\Big\langle\frac{B^2}{B_\varphi^2}\frac{\hat w}{\hat L_B}\Big[\hat V_\parallel+\frac{\lambda\hat V^2}{2\hat V_\parallel}B\Big]\Big\rangle_\vartheta^{p_\varphi} .\label{eq:omD}
\end{equation}
The last term of $\omega_D$ in Eq.~\eqref{eq:D221}, which contains $\vartheta'$, is not included in~\eqref{eq:omD}.
Equation~\eqref{eq:D220} in normalised form is then
\begin{align}
&\Big[\frac{\hat w}{\hat L_q}\hat p_\varphi\,\Theta(\lambda_c-\lambda)-\hat\rho_{\vartheta j}\hat\omega_D\notag\\
&\quad-\frac{\partial}{\partial\hat p_\varphi}\Big|_{\xi,\vartheta}\frac12\Big\langle\frac{\hat\rho_{\vartheta j}}{\hat V_\parallel}\hat\Phi\Big\rangle_\vartheta^{p_\varphi}\Big]\frac{\partial g_j^{(0)}}{\partial\xi}\Big|_{p_\varphi,\vartheta,\lambda,V;\sigma}\notag\\
&+\Big[\frac{\partial}{\partial\xi}\Big|_{p_\varphi,\vartheta}\frac12\Big\langle\frac{\hat\rho_{\vartheta j}}{\hat V_\parallel}\hat\Phi\Big\rangle_\vartheta^{p_\varphi}\notag\\
&\quad-\frac14\frac{\hat w}{\hat L_q}\sin\xi\,\Theta(\lambda_c-\lambda)\Big]\frac{\partial g_j^{(0)}}{\partial\hat p_\varphi}\Big|_{\vartheta,\xi,\lambda,V;\sigma}=\hat C_j ,\label{eq:D235}
\end{align}
where $\hat C_j$ denotes the orbit-averaged collision term on the right-hand side of Eq.~\eqref{eq:D220}. In terms of the stream function $S$, Eqs.~(20) and (21) of Ref.~\onlinecite{dud21} give
\begin{align}
&\Big[\frac{\hat w}{\hat L_q}\hat p_\varphi\,\Theta(\lambda_c-\lambda)-\hat\rho_{\vartheta j}\hat\omega_D\notag\\
&\quad-\frac{\partial}{\partial\hat p_\varphi}\Big|_{\xi,\vartheta}\frac12\Big\langle\frac{\hat\rho_{\vartheta j}}{\hat V_\parallel}\hat\Phi\Big\rangle_\vartheta^{p_\varphi}\Big]\frac{\partial g_j^{(0)}}{\partial\xi}\Big|_{S,\vartheta,\lambda,V;\sigma}=\hat C_j\notag\\[1ex]
&S=\frac{\hat w}{4\hat L_q}\Big[2\Big(\hat p_\varphi-\frac{\hat\omega_D\hat\rho_{\vartheta j}\hat L_q}{\hat w}\Big)^2-\cos\xi\Big]\Theta(\lambda_c-\lambda)\notag\\
&\qquad-\hat\omega_D\hat\rho_{\vartheta j}\hat p_\varphi\,\Theta(\lambda-\lambda_c)-\frac12\Big\langle\frac{\hat\rho_{\vartheta j}}{\hat V_\parallel}\hat\Phi\Big\rangle_\vartheta^{p_\varphi} .\label{eq:D236}
\end{align}

The coefficient in square brackets in the first equation of~\eqref{eq:D236} is denoted by $A$. Direct differentiation of the expression for $S$ in~\eqref{eq:D236} gives
\begin{align}
\frac{\partial S}{\partial\hat p_\varphi}\Big|_\xi&=A,\notag\\
-\frac{\partial S}{\partial\xi}\Big|_{\hat p_\varphi}&=
\frac{\partial}{\partial\xi}\Big|_{p_\varphi,\vartheta}\frac12\Big\langle\frac{\hat\rho_{\vartheta j}}{\hat V_\parallel}\hat\Phi\Big\rangle_\vartheta^{p_\varphi}
-\frac14\frac{\hat w}{\hat L_q}\sin\xi\,\Theta(\lambda_c-\lambda) ,\label{eq:SA}
\end{align}
that is, $-\partial S/\partial\xi$ coincides with the second bracket of~\eqref{eq:D235}. Hence the left-hand side of~\eqref{eq:D235} is $A\,\partial/\partial\xi$ at fixed $S$.

\section{Scales of the problem}\label{app:scales}

The numbers below are order-of-magnitude estimates for a $2/1$ island in DIII-D: $R=1.75$~m, $B=1.94$~T, $T_e=T_i=1.6$~keV, deuterium, $\varepsilon=0.26$, $s=1.5$--$2.5$, radial half-width of the island $w_r=2.5$--$4$~cm. The layer has $x=0.7$, $N_i=n=1$ and $\sigma_\Omega=0.05$--$0.3$. Then
\begin{equation}
\underbrace{\Delta=\frac{w_r}{r_s}\sim\frac{e\Phi_0}{T_e}}_{0.05\text{--}0.09},\quad
\underbrace{q_s'w\simeq sq_s\Delta}_{0.16\text{--}0.43},\quad
\underbrace{\ell_i=\frac{N_i}{q_s'wx}\sim\Delta^{-1}}_{3\text{--}9} .\label{eq:sc-delta}
\end{equation}
A radial length $L$ is $4xL/w_r$ in units of $\Omega$. The Larmor radius $\rho_j=(\varepsilon/q)\rho_{\vartheta j}$, the excursion of a passing particle and the banana width are in these units
\begin{align}
&\underbrace{\rho_e}_{0.005\text{--}0.008}<\underbrace{\varepsilon\rho_{\vartheta e}}_{0.010\text{--}0.016}
<\underbrace{\sqrt{2\varepsilon}\,\rho_{\vartheta e}}_{0.03\text{--}0.04}<\sigma_\Omega ,\label{eq:sc-len-e}\\
&\sigma_\Omega\lesssim\underbrace{\rho_i}_{0.3\text{--}0.5}<\underbrace{\varepsilon\rho_{\vartheta i}}_{0.6\text{--}0.9}
<\underbrace{\sqrt{2\varepsilon}\,\rho_{\vartheta i}}_{1.6\text{--}2.6} .\label{eq:sc-len-i}
\end{align}
The electron lengths are small at $\sigma_\Omega=0.3$. At $\sigma_\Omega=0.05$ the banana width is $0.5$--$0.9$ of the width of the layer.

The terms dropped for passing electrons are small if
\begin{equation}
\Delta\ll1,\qquad\underbrace{\frac{\varepsilon^2}{q^2}}_{0.017}\ll\sigma_\Omega,\qquad
\underbrace{\frac nx\Big(\varepsilon+\frac1s\Big)\rhoth{e}}_{0.013\text{--}0.028}\ll\sigma_\Omega ,\label{eq:sc-cond}
\end{equation}
where $\rhoth{j}=\rho_{\vartheta j}/w_r$. The third condition does not hold for ions. For trapped electrons the terms are compared with the bounce motion, and the conditions are
\begin{align}
&4x\sqrt{2\varepsilon}\,\rhoth{e}\ll\sigma_\Omega,\notag\\
&\underbrace{\frac{N_i\rhoth{e}}{sx\sqrt\varepsilon}}_{0.015\text{--}0.04}
<\underbrace{\frac{\nu_{ee}+\nu_{ei}}{\varepsilon\omega_b}}_{0.08\text{--}0.10}
\lesssim\underbrace{\frac{e\Phi_0}{2\varepsilon T_e}}_{0.10\text{--}0.17}\ll1 .\label{eq:sc-cond-tr}
\end{align}
The second line contains the precession, the scattering out of the trapped range and the change of the energy in $\Phi_0$ along the orbit.

\section{Phase-weighted average derivation}\label{app:checks}
This appendix gives the steps that lead to Eq.~\eqref{eq:resp-S} and the estimates of the terms that are not kept. We multiply~\eqref{eq:resp-p} by $\exp[i(\Lambda_j+k\vartheta)]$ and take the average~\eqref{eq:D224}. Below all averages are $\langle\dots\rangle_\vartheta^{\pphi}$, and $\langle b_j\rangle$, $\langle k_j\rangle$ are the averages of the second and third brackets of~\eqref{eq:resp-p} given in Sec.~\ref{sec:phase-average}.

\paragraph{First term.} Integrate by parts and the boundary terms vanish by periodicity. With the property~(i),
\begin{align}
\frac1q\Big\langle e^{i(\Lambda_j+k\vartheta)}\frac{\partial g_j^{\rm lyr}}{\partial\vartheta}\Big\rangle
={}&-\frac{i(N_i+k)}{q}\,\bar g_k\notag\\
&-i\ell_i\big\langle\tilde k_j\,e^{i(\Lambda_j+k\vartheta)}g_j^{\rm lyr}\big\rangle .\label{eq:avg1}
\end{align}
Here the first bracket of~\eqref{eq:resp-p} is taken as unity. Its other two terms are considered below.

\paragraph{Third term} (with $\partial/\partial\xi$). The bracket is split into its average and $\tilde k_j$. In the part with $\tilde k_j$ the fast phase is separated: $\partial_\xi g_j^\lyr=i\ell_ig_j^\lyr+(\partial_\xi-i\ell_i)g_j^\lyr$. This gives
\begin{align}
\Big\langle e^{i(\Lambda_j+k\vartheta)}k_j\frac{\partial g_j^{\rm lyr}}{\partial\xi}\Big\rangle
={}&\langle k_j\rangle\Big\langle e^{i(\Lambda_j+k\vartheta)}\frac{\partial g_j^{\rm lyr}}{\partial\xi}\Big\rangle\notag\\
&+i\ell_i\big\langle\tilde k_j\,e^{i(\Lambda_j+k\vartheta)}g_j^{\rm lyr}\big\rangle\notag\\
&+\big\langle\tilde k_j\,e^{i(\Lambda_j+k\vartheta)}(\partial_\xi-i\ell_i)g_j^{\rm lyr}\big\rangle .\label{eq:avg3}
\end{align}
The last term of~\eqref{eq:avg1} and the second term of~\eqref{eq:avg3} cancel. The additional phase $k\vartheta$ adds only the number $k$ to $\partial\Lambda_j/\partial\vartheta$, so the cancellation holds for every $k$.

\paragraph{Second term} (with $\partial/\partial\pphi$). The bracket is split in the same way:
\begin{align}
\Big\langle e^{i(\Lambda_j+k\vartheta)}b_j\frac{\partial g_j^{\rm lyr}}{\partial p_\varphi}\Big\rangle
={}&\langle b_j\rangle\Big\langle e^{i(\Lambda_j+k\vartheta)}\frac{\partial g_j^{\rm lyr}}{\partial p_\varphi}\Big\rangle\notag\\
&+\Big\langle\tilde b_j\,e^{i(\Lambda_j+k\vartheta)}\frac{\partial g_j^{\rm lyr}}{\partial p_\varphi}\Big\rangle .\label{eq:avg2}
\end{align}

\paragraph{Substitution of the expansion.} In the parts with $\langle k_j\rangle$ and $\langle b_j\rangle$ the relations~\eqref{eq:comm} are used. In all averages that still contain $g_j^\lyr$ we substitute the expansion~\eqref{eq:exp}. The phase of the weight cancels with that of each term, $\exp[i(k-k')\vartheta]$ remains under the average, and the amplitudes are taken out of it. The sum of the first three terms of~\eqref{eq:resp-p} is then
\begin{align}
&\langle k_j\rangle\frac{\partial\bar g_k}{\partial\xi}\Big|_{p_\varphi}+\langle b_j\rangle\frac{\partial\bar g_k}{\partial p_\varphi}-\frac{i(N_i+k)}{q}\,\bar g_k\notag\\
&+\sum_{k'\neq k}\Big[\big\langle e^{i(k-k')\vartheta}\tilde k_j\big\rangle\,(\partial_\xi-i\ell_i)\bar g_{k'}\notag\\
&\qquad+\big\langle e^{i(k-k')\vartheta}\tilde b_j\big\rangle\,\frac{\partial\bar g_{k'}}{\partial p_\varphi}\Big]\notag\\
&-i\sum_{k'}\Big\langle e^{i(k-k')\vartheta}\Big(k_j\frac{\partial}{\partial\xi}+b_j\frac{\partial}{\partial p_\varphi}\Big)\Lambda_j\Big\rangle\,\bar g_{k'} .\label{eq:avg123}
\end{align}
The term $k'=k$ is absent from the first sum because the averages of $\tilde k_j$ and $\tilde b_j$ are zero. In the second sum the parts with $\langle k_j\rangle$ and $\tilde k_j$ have added up to $k_j$, and those with $\langle b_j\rangle$ and $\tilde b_j$ to $b_j$. Only the first line is kept. The two sums couple the harmonic $k$ to the other harmonics.

\paragraph{Other terms of the first bracket and the velocity term.} By the property~(i), $\partial_\vartheta[\bar g_{k'}e^{-i(\Lambda_j+k'\vartheta)}]=-i(N_i+k'+\ell_iq\tilde k_j)\,\bar g_{k'}e^{-i(\Lambda_j+k'\vartheta)}$, and the terms of the first bracket other than unity give
\begin{align}
&-\frac iq\sum_{k'}\Big\langle e^{i(k-k')\vartheta}\Big[-I\frac{\partial}{\partial\psi}\Big(\frac{V_\parallel}{\omega_{cj}}\Big)
+\frac{I}{V_\parallel B_0}\frac{\partial\Phi_0}{\partial\psi}\Big]\notag\\
&\qquad\times\big(N_i+k'+\ell_iq\tilde k_j\big)\Big\rangle\,\bar g_{k'} .\label{eq:pe-add}
\end{align}
The velocity operator acts on the amplitude and on the phase of each term:
\begin{align}
&-\frac{eZ_j}{m_jqV}\sum_{k'}\Big\langle e^{i(k-k')\vartheta}\frac{\partial\Phi_0}{\partial\vartheta}\Big|_{p_\varphi,\xi}
\Big[\Big(\partial_V-\frac{2\lambda}{V}\partial_\lambda\Big)\bar g_{k'}\notag\\
&\qquad-i\,\bar g_{k'}\Big(\partial_V-\frac{2\lambda}{V}\partial_\lambda\Big)\Lambda_j\Big]\Big\rangle .\label{eq:pe-vel}
\end{align}

\paragraph{Averaged equation in the variables $(\pphi,\xi)$.} By leaving only the first line of~\eqref{eq:avg123}, the averaged response equation is
\begin{align}
&\langle k_j\rangle\frac{\partial\bar g_k}{\partial\xi}\Big|_{p_\varphi}+\langle b_j\rangle\frac{\partial\bar g_k}{\partial p_\varphi}-\frac{i(N_i+k)}{q}\,\bar g_k\notag\\
&=\Big\langle e^{i(\Lambda_j+k\vartheta)}\Big[\frac{R^2B}{IV_\parallel}C_j\big(g_j^{\rm lyr}\big)-(\text{source }\eqref{eq:source})\Big]\Big\rangle .\label{eq:resp-avg}
\end{align}
The left-hand side of~\eqref{eq:resp-avg} is the left-hand side of the island Eq.~\eqref{eq:D220} with one new term, $-[i(N_i+k)/q]\,\bar g_k$. The change from $(\pphi,\xi)$ to $(S,\xi)$ is therefore the same as in Eq.~\eqref{eq:SA}, and it gives Eq.~\eqref{eq:resp-S}.

\paragraph{Terms that were omitted.} Now lets estimate the sizes of the omitted terms when $k=0$. Each of them is compared with the ~\eqref{eq:Tstar}, which is what remains of the kept terms at the resonance. The amplitudes contain the factor $\exp(i\ell_i\xi)$ so we write $\bar g_k=\widehat g_k(\Omega,\xi)\exp(i\ell_i\xi)$ with $\Omega=2x^2-\cos n\xi$ where $x=(\psi-\psi_s)/w$. At fixed $p_\varphi$, $x=p_\varphi/w+IV_\parallel/(\omega_{cj}w)$. Then
\begin{align*}
(\partial_\xi-i\ell_i)\bar g_k&=e^{i\ell_i\xi}\Big(\frac{\partial\widehat g_k}{\partial\xi}\Big|_\Omega+n\sin n\xi\,\frac{\partial\widehat g_k}{\partial\Omega}\Big),\\
\frac{\partial\bar g_k}{\partial p_\varphi}&\approx e^{i\ell_i\xi}\,\frac{4x}{w}\,\frac{\partial\widehat g_k}{\partial\Omega} .
\end{align*}
According to \eqref{eq:Xder} the biggest contribution comes from the radial part of the $\partial_\xi$ derivative, therefore
\begin{equation*}
\big|(\partial_\xi-i\ell_i)\bar g_k\big|\sim\frac{n}{\sigma_\Omega}\,\bar g_{k*},\qquad
\Big|\frac{\partial\bar g_k}{\partial p_\varphi}\Big|\sim\frac{4x}{w\,\sigma_\Omega}\,\bar g_{k*} .
\end{equation*}

\paragraph{Oscillating parts of the coefficients.} To leading order the averages are $\langle k_j\rangle=A=q_s'wx/q$ and $\langle b_j\rangle=c_\psi/q$ with $c_\psi=-nq_s\tilde\psi\sin n\xi=-(n/4)\,q_s'w^2\sin n\xi$. The estimates below are for $n$, $x$ and the magnetic shear $s$ of order unity ($q_s'w\sim sq\Delta$), strongly passing particles and $e\Phi_0/T_j\sim\Delta$. The oscillating parts $\tilde k_j=k_j-\langle k_j\rangle$ and $\tilde b_j=b_j-\langle b_j\rangle$ are as follows.

(i)~The first three terms of~\eqref{eq:ktilde} correspond to the magnetic part of $\tilde k_j$. For the first term $\frac{q_s'}{q}\frac{IV_\parallel}{\omega_{cj}}$ its average was calculated in $\omega_D$. Along the $\vartheta$ orbit the biggest contribution comes from the $R=R_0(1+\varepsilon\cos\vartheta)$ term. Therefore $\frac{IV_\parallel}{\omega_{cj}}-\Big\langle\frac{IV_\parallel}{\omega_{cj}}\Big\rangle\approx\varepsilon\cos\vartheta\,\Big\langle\frac{IV_\parallel}{\omega_{cj}}\Big\rangle\sim\varepsilon\hat\rho_{\vartheta j}w$ at fixed $\pphi$. The first term is then of order $(q_s'w/q)\,\varepsilon\rhoth{j}$. The magnetic drift along $\xi$, which is described by the terms 2 and 3 of ~\eqref{eq:ktilde}, is of the same order. Relative to $\langle k_j\rangle$ this is $\varepsilon\rhoth{j}/x$.

(ii)~Electrostatic part of $\tilde k_j$ is all terms that are proportional to $\Phi_0$ including those in $\omega_{E,\xi}$: $\tilde k_j^{\rm el}=-\big(R^2B_0/(IV_\parallel)\,\partial_\psi\Phi_0-\omega_{E,\xi}\big).$ We follow the ordering of Ref.~\onlinecite{dud21}, where the term with $\partial\Phi/\partial\vartheta$ is kept in Eq.~(11) together with the drift terms. This corresponds to a potential that changes along $\vartheta$ at fixed $\psi$, $\xi$ by an amount of its own order, $\partial_\vartheta\Phi_0\sim\Phi_0$. Then $\partial_\psi\Phi_0$ changes along the orbit in the same way, and $\tilde k_j^{\rm el}\sim\omega_{E,\xi}$. Since averaging is performed at fixed $\pphi$ the orbit radius changes as well, $\delta\psi(\vartheta)\sim\varepsilon\hat\rho_{\vartheta j}\,w\cos\vartheta$ according to $\psi-\psi_s=p_\varphi+\frac{IV_\parallel}{\omega_{cj}}(\psi,\vartheta)$, and the factor $R^2B_0/\Vpar$ changes by the relative amount $\varepsilon$. These two changes are smaller. For $e\Phi_0/T_j\sim\Delta$ the drift $\omega_{E,\xi}$ is of order $\rhoth{j}/(sx)$ of $\langle k_j\rangle$, so that this part is~(i) multiplied by $1/(\varepsilon s)$.

(iii)~Magnetic part of $\tilde b_j$. The right-hand side of $\frac{qR^2}{I}(\mathbf B_1\cdot\nabla\psi)$ depends on $\vartheta$ only through $B_\vartheta^2/B_\varphi^2=|\nabla\psi|^2/I^2\sim\varepsilon^2/q^2$, and this ratio changes over a flux surface by a relative amount of order $\varepsilon$. Relative to $\langle b_j\rangle$ the oscillating part is therefore of order $\varepsilon^3/q^2$.

(iv)~Electric part of $\tilde b_j$, just like in the $\tilde k_j$ case, is of order $\omega_{E,r}$. Relative to $\langle b_j\rangle$ this part is of the same order as~(ii).

To first order in $\varepsilon$ the magnetic parts vary as $\cos\vartheta=(e^{i\vartheta}+e^{-i\vartheta})/2$. Their Fourier harmonics with $k-k'=\pm1$ are therefore of the sizes~(i) and~(iii), and those with $k-k'=\pm2$ are smaller by a further factor $\varepsilon$. The electric parts have the harmonics of $\Phi_0$ in $\vartheta$. We take the sizes~(ii) and~(iv) for the harmonics $\pm1$ and assume that the higher ones are not larger. Each $k$ is then coupled to its two neighbours. Together, the first sum of~\eqref{eq:avg123} for the $k=0$, compared to the largest term~\eqref{eq:Tstar}, is of order
\begin{equation}
\frac{n}{\sigma_\Omega}\Big[\frac{\varepsilon^3}{q^2}+\Big(\varepsilon+\frac1s\Big)\frac{\rhoth{j}}{x}\Big]\frac{\bar g_{\pm1*}}{\bar g_{0*}} .\label{eq:rat1}
\end{equation}

\paragraph{Second sum of~\eqref{eq:avg123}.} As it can be seen from the definition, the average change of the $\Lambda$ along the $\vartheta$ orbit is $|\Lambda_j-N_i\vartheta|\sim\ell_iq\,|\tilde k_j|\sim N_i\,(\varepsilon+1/s)\,\hat\rho_{\vartheta j}/x$, because $\ell_iq_s'wx=N_i$ at the resonance. The characteristic length scale of the magnetic part of $\Lambda$ is the equilibrium scale. The electric part of $\Lambda$ changes on the island scale therefore the biggest contribution to $\partial_{\pphi}\Lambda$ comes from $\partial_\psi\Phi_0$ and we can estimate $b_j\,\partial\Lambda_j/\partial p_\varphi\sim(n/4)(q_s'w/q)\,|\sin n\xi|\,|\Lambda_j-N_i\vartheta|.$ At the same time $\partial\Lambda_j/\partial\xi\sim |\Lambda_j-N_i\vartheta|$ therefore $k_j\,\partial\Lambda_j/\partial\xi\sim(q_s'wx/q)\,|\Lambda_j-N_i\vartheta| .$ By the property~(iii) the term $k'=k$ contains only the products of the oscillating parts. Reusing the estimates for $\tilde k_j$ given above we can write for the terms $k'=\pm1$ and $k'=0$ for the case $k=0$, relative to $\mathcal T_*$,
\begin{align}
&nN_i\Big(\varepsilon+\frac1s\Big)\frac{\rhoth{j}}{x}\,\frac{\bar g_{\pm1*}}{\bar g_{0*}},\notag\\
&nN_i\Big(\varepsilon+\frac1s\Big)\frac{\rhoth{j}}{x}\Big[\frac{\varepsilon^3}{q^2}+\Big(\varepsilon+\frac1s\Big)\frac{\rhoth{j}}{x}\Big] .\label{eq:rat23}
\end{align}

\paragraph{Other terms of the first bracket.} The ratio $\Vpar/\omega_{cj}$ changes on the equilibrium scale, and $\Phi_0$ on the scale of the island, so that in the normalisation~\eqref{eq:D231} $I\partial_\psi(\Vpar/\omega_{cj})\sim\rhoth{j}\,\varepsilon\Delta$ and $[I/(\Vpar B_0)]\,\partial_\psi\Phi_0\sim\rhoth{j}\,e\Phi_0/(2T_j)$. In the term $k'=k$ of~\eqref{eq:pe-add} their average multiplies $N_i+k$: the resonance is displaced by this relative amount. The terms $k'\neq k$ contain the oscillating parts and multiply the neighbouring amplitudes. The oscillating part of the magnetic term is smaller than its average by a further factor $\varepsilon$, that of the electric term is of the order of its average.

\paragraph{Velocity term.} Just like with the other terms we compare it to \eqref{eq:Tstar}. For passing particles, there are no small scales in velocity direction, therefore the velocity derivative of an amplitude is of order $\bar g_{k'*}/V_{Tj}$. With $\partial_\vartheta\Phi_0\sim\Phi_0$ [see~(ii)] and $m_jV_{Tj}^2=2T_j$ the coefficient of the term~\eqref{eq:pe-vel} is then of order $(1/q)\,e\Phi_0/(2T_j)$. In relation to the coefficient $q_s'wx/q$ of~\eqref{eq:Tstar} this is $e\Phi_0/(2T_jq_s'wx)$, that is $1/(2sqx)$ for $e\Phi_0/T_j\sim\Delta$. It is not small. An integration by parts gives $\langle e^{i(k-k')\vartheta}\partial_\vartheta\Phi_0|_{\pphi,\xi}\rangle=-i(k-k')\langle e^{i(k-k')\vartheta}\Phi_0\rangle$, which vanishes for $k'=k$. The term therefore multiplies either a neighbouring amplitude or the velocity derivative of the phase, which is of order $|\Lambda_j-N_i\vartheta|/V_{Tj}$. The $k=0$ term, relative to $\mathcal T_*$, is of order
\begin{equation}
\frac{e\Phi_0}{2T_jq_s'wx}\Big[\frac{\bar g_{\pm1*}}{\bar g_{0*}}+N_i\Big(\varepsilon+\frac1s\Big)\frac{\rhoth{j}}{x}\Big] .\label{eq:rat-vel}
\end{equation}
At fixed $\pphi$ the amplitude depends on the velocity also through $S$. By Eqs.~\eqref{eq:D236} and~\eqref{eq:omD}, $(\partial_V-(2\lambda/V)\partial_\lambda)S\approx A\rhoth{j}\langle\hat V/\hat V_\parallel\rangle/V_{Tj}$ at fixed $\hat p_\varphi$. This part of the term is a displacement across the contours, and it is of the same order as the electric part of~\eqref{eq:rat1}.

\paragraph{Neighbouring harmonics.} The ratios~\eqref{eq:rat1}, \eqref{eq:rat23} and~\eqref{eq:rat-vel} contain $\bar g_{\pm1*}/\bar g_{0*}$. At the resonance of the main harmonic, $\ell_iqA=N_i$, the detuning in the equation for $k=\pm1$ does not vanish and equals $\mp(i/q)\,\widehat g_{\pm1}$.The derivative along the contour is smaller by the factor $q_s'wx$ and is dropped. The magnitude of $\widehat g_{\pm1}$ is then $q$ times the magnitude of the other terms of this equation, which we now estimate. (a)~The first sum of~\eqref{eq:avg123} in the equation for $k=\pm1$ contains the term $k'=0$, which is proportional to $\bar g_0$: the oscillating parts $\tilde k_e$ and $\tilde b_e$ of the coefficients couple the main harmonic to its neighbours. With the estimates (i)--(iv) this term contributes to $\widehat g_{\pm1}$ an amount of order $q_s'wx\,(n/\sigma_\Omega)[\varepsilon^3/q^2+(\varepsilon+1/s)\rhoth{e}/x]\,\bar g_{0*}$. (b)~Same is true for the velocity term. The term $k'=0$ of~\eqref{eq:pe-vel} is $(ik/q)[eZ_e/(m_eV)]\langle e^{ik\vartheta}\Phi_0\rangle(\partial_V-(2\lambda/V)\partial_\lambda)\bar g_0$. With the detuning $-(ik/q)\,\widehat g_k$ its contribution to $\widehat g_k$ is
\begin{equation}
\frac{eZ_e}{m_eV}\big\langle e^{ik\vartheta}\Phi_0\big\rangle\Big(\partial_V-\frac{2\lambda}{V}\partial_\lambda\Big)\widehat g_0,\qquad k=\pm1 ,\label{eq:pe-energy}
\end{equation}
with the derivatives at fixed $\pphi$. This is the change of the energy in $\Phi_0$ along the orbit: an electron keeps $m_eV^2/2+eZ_e\Phi_0$ constant, so that its $V$ changes with $\vartheta$. This part is at most $e\Phi_0/(2T_e)$ of $\bar g_{0*}$. (c)~The layer field also drives $\widehat g_{\pm1}$ directly, through the source~\eqref{eq:source} in the equation for $k=\pm1$. The weight $e^{i\Lambda_e}$ removes the fast phase of the source, and its harmonics $\pm1$ are nonzero only because the amplitude of the source depends on $\vartheta$. In the leading expression~\eqref{eq:B2gradOm} two factors depend on $\vartheta$ at fixed $\pphi$, $\xi$. The first is $R^2B_0/I\approx R_0(1+\varepsilon\cos\vartheta)$, whose harmonics $\pm1$ are $\varepsilon/2$ of its average. It follows from the form~\eqref{eq:layer-field} of the layer potential and is absent if $A_i$ is replaced by $A_iR_0/R$, as in the island field~\eqref{eq:island-field}. The second is the envelope $G_i(\Omega)$: at fixed $\pphi$ the radial position oscillates along the orbit by $\varepsilon\rhoth{e}w$, and the harmonics $\pm1$ of $G_i$ are of the relative size $2x\varepsilon\rhoth{e}/\sigma_\Omega$. Let $s_0$ be the average of the amplitude of the source over $\vartheta$ and $s_{\pm1}$ its harmonics $\pm1$. The direct contribution to $|\widehat g_{\pm1}|$ is then $q\,s_{\pm1}$. For the main harmonic Eq.~\eqref{eq:resp-S} without collisions, divided by $A=q_s'wx/q$, is
\begin{equation*}
\frac{\partial\widehat g_0}{\partial\xi}+i\kappa\,\widehat g_0=-\frac{q\,s_0}{q_s'wx},\qquad
\kappa=\ell_i-\frac{N_i}{q_s'wx} .
\end{equation*}
At the resonance $\xi_*$ the rate $\kappa$ is zero. On a contour of $\Omega$ $dx/d\xi=-n\sin n\xi/(4x)$, so that $|d\kappa/d\xi|=N_in|\sin n\xi_*|/(4q_s'wx^3)$, and in one passage the amplitude is accumulated over the length $\Delta\xi=(2\pi/|d\kappa/d\xi|)^{1/2}$. This gives $\bar g_{0*}\approx q\,s_0\,\Delta\xi/(q_s'wx)$, and the direct contribution to $\bar g_{\pm1*}/\bar g_{0*}$ is $(s_{\pm1}/s_0)\,q_s'wx/\Delta\xi$. The sum of (a), (b) and (c) is
\begin{align}
\frac{\bar g_{\pm1*}}{\bar g_{0*}}\lesssim{}&q_s'wx\,\frac{n}{\sigma_\Omega}\Big[\frac{\varepsilon^3}{q^2}+\Big(\varepsilon+\frac1s\Big)\frac{\rhoth{e}}{x}\Big]+\frac{e\Phi_0}{2T_e}\notag\\
&+\Big(\frac{N_i\,n\,q_s'wx\,|\sin n\xi_*|}{8\pi x^2}\Big)^{1/2}\Big(\frac\varepsilon2+\frac{2x\varepsilon\rhoth{e}}{\sigma_\Omega}\Big) .\label{eq:pe-ratio}
\end{align}

\paragraph{Collision term for electrons.} We take the collision operator of Ref.~\onlinecite{dud21}, which conserves particles and momentum. For electrons Eq.~(B2) there is
\begin{align}
C_e(g_e)={}&2\big[\nu_{ee}(V)+\nu_{ei}(V)\big]\frac{(1-\lambda B_0)^{1/2}}{B_0}\notag\\
&\times\frac{\partial}{\partial\lambda}\Big|_\psi\Big(\lambda(1-\lambda B_0)^{1/2}\frac{\partial g_e}{\partial\lambda}\Big|_\psi\Big)\notag\\
&+\frac{V_\parallel f_e^M}{V_{Te}^2}\big[\nu_{ee}\,\bar u_{\parallel e}(g_e)+2\nu_{ei}\,u_{\parallel i}(g_i)\big] ,\label{eq:coll-op}
\end{align}
with $\nu_{ej}(V)=\nu_{ej}(V_{Te})(V_{Te}/V)^3$, $\bar u_{\parallel j}=[3\pi^{1/2}V_{Tj}^3/(2n_0)]\int d\mathbf V\,V_\parallel g_j/V^3$ and $u_{\parallel j}=(1/n_0)\int d\mathbf V\,V_\parallel g_j$. The derivatives with respect to $\lambda$ are taken at fixed position. Multiplied by $R^2B_0/(I\Vpar)$, with $\Vpar=\sigma V(1-\lambda B_0)^{1/2}$, the factor of the first term becomes $2\sigma(\nu_{ee}+\nu_{ei})R^2/(IV)$ and that of the second $(R^2B_0/I)\,f_e^M/V_{Te}^2$. These are the two terms of Eq.~\eqref{eq:pe-coll-S}. Let us compare three parts of the scattering term with the one that was kept in Eq.~\eqref{eq:pe-coll}.

(a)~For one term of~\eqref{eq:exp}, $\partial_\lambda[\bar g_{k'}e^{-i(\Lambda_e+k'\vartheta)}]=e^{-i(\Lambda_e+k'\vartheta)}[\partial_\lambda\bar g_{k'}-i\,\bar g_{k'}\,\partial_\lambda\Lambda_e]$. Applied twice, this adds to $\partial_\lambda\big(\lambda(1-\lambda B_0)^{1/2}\partial_\lambda\bar g_{k'}\big)$ in~\eqref{eq:pe-coll-S} the terms
\begin{align}
&-2i\lambda(1-\lambda B_0)^{1/2}\frac{\partial\Lambda_e}{\partial\lambda}\frac{\partial\bar g_{k'}}{\partial\lambda}\notag\\
&-i\,\bar g_{k'}\frac{\partial}{\partial\lambda}\Big(\lambda(1-\lambda B_0)^{1/2}\frac{\partial\Lambda_e}{\partial\lambda}\Big)\notag\\
&-\lambda(1-\lambda B_0)^{1/2}\Big(\frac{\partial\Lambda_e}{\partial\lambda}\Big)^2\bar g_{k'} .\label{eq:pe-C}
\end{align}
For strongly passing electrons $|\partial\Lambda_e/\partial\lambda|\sim N_i(\varepsilon+1/s)(\rhoth{e}/x)\,B_0$, so relative to the term kept they are of order $N_i(\varepsilon+1/s)\rhoth{e}/x$ or smaller.

(b)~Change of $S$ in pitch angle scattering. By Eq.~\eqref{eq:pphi}, $\partial\pphi/\partial\lambda|_{\psi}=IV^2B_0/(2\omega_{ce}\Vpar)$. The amplitude depends on $\pphi$ through $S$, and $S$ itself depends on $\lambda$ at fixed $\pphi$ through $\hat\omega_D$. With the potential term of $S$ in~\eqref{eq:D236} neglected, $\partial S/\partial\lambda|_{\hat p_\varphi}=-A\rhoth{e}(\hat L_q/\hat w)\,\partial\hat\omega_D/\partial\lambda$. By Eq.~\eqref{eq:omD} and $\partial_\lambda\langle\hat V_\parallel\rangle=-\langle\hat V^2B_0/(2\hat V_\parallel)\rangle$ the orbit-averaged part of the change of $\pphi$ is cancelled by this dependence, and
\begin{align}
\frac{\partial S}{\partial\lambda}\Big|_\psi={}&A\,\rhoth{e}\Big\{\frac{\hat V^2B_0(\psi)}{2\hat V_\parallel}-\Big\langle\frac{\hat V^2B_0(\psi)}{2\hat V_\parallel}\Big\rangle\notag\\
&-\frac{\hat L_q}{\hat w}\frac{\partial}{\partial\lambda}\Big\langle\frac{B^2}{B_\varphi^2}\frac{\hat w}{\hat L_B}
\Big[\hat V_\parallel+\frac{\lambda\hat V^2B}{2\hat V_\parallel}\Big]\Big\rangle\Big\} .\label{eq:pe-dlamS}
\end{align}
Here $\rhoth{e}$ is taken at $B_0(\psi)$. The first two terms contain $B_0(\psi)$ and not $B_0(\psi,\vartheta)$ because the ratio $B_0/\omega_{ce}$ in $\partial\pphi/\partial\lambda|_\psi$ does not depend on $\vartheta$. To first order in $\varepsilon$ they give Eq.~\eqref{eq:pe-dS1}. The third is the magnetic drift; it does not depend on $\vartheta$ and is of order $\varepsilon^2/s$. With $S=(\hat w/4\hat L_q)\Omega$ and $A=(\hat w/\hat L_q)x$ the derivative $\partial\Omega/\partial\lambda|_\psi$ is $4x\rhoth{e}$ times the curly bracket, so the second term of~\eqref{eq:pe-dS} relative to the first is of order $4x\varepsilon\rhoth{e}/\sigma_\Omega$. The potential term of $S$ adds to~\eqref{eq:pe-dlamS} a part that does not depend on $\vartheta$, $-(\rhoth{e}/4)\,\langle\hat\Phi\,\hat V^2B_0/\hat V_\parallel^3\rangle$; it is not included.

(c)~Neighbouring harmonics. In Eq.~\eqref{eq:pe-coll} the elements $k'\neq k$ contain the harmonic $k-k'$ of $(R^2/I)(1-\lambda B_0)^{1/2}$. For $R=R_0(1+\varepsilon\cos\vartheta)$, $B_0(\psi,\vartheta)=B_0(\psi)(1-\varepsilon\cos\vartheta)$ and $\varepsilon\lambda B_0(\psi)\ll1-\lambda B_0(\psi)$,
\begin{equation}
\frac{\big\langle e^{\pm i\vartheta}(R^2/I)(1-\lambda B_0)^{1/2}\big\rangle}{\big\langle(R^2/I)(1-\lambda B_0)^{1/2}\big\rangle}
=\varepsilon\Big[1+\frac{\lambda B_0(\psi)}{4[1-\lambda B_0(\psi)]}\Big] ,\label{eq:pe-W1}
\end{equation}
and the harmonics $\pm2$ are smaller by a further factor $\varepsilon$.

Near the trapped--passing boundary these estimates have to be checked via direct computation: the orbit width $\varepsilon\rhoth{e}$ is replaced by $\sqrt\varepsilon\,\rhoth{e}$, the factor $1/\Vpar$ in the electric terms is large, and the expansion~\eqref{eq:pe-W1} can fail.

\section{Bounce-phase average derivation}\label{app:trapped}
This appendix gives the steps that lead to Eqs.~\eqref{eq:tr-side} and~\eqref{eq:tr-main} and the estimates of the terms that are not kept. Here $\lambda>\lambda_c$, and all averages are the trapped average~\eqref{eq:D224} taken along the line~\eqref{eq:tr-line}.

\paragraph{The two signs.} For a term $X$ the trapped average contains the sums
\begin{equation}
\sum_\sigma\sigma X=X_+-X_-,\qquad\sum_\sigma\sigma\frac{X}{V_\parallel}=\frac{X_++X_-}{|V_\parallel|} ,\label{eq:tr-sign}
\end{equation}
where $X_\pm$ are the values of $X$ for $\sigma=\pm1$. A term that is the same for the two signs drops out of the first sum. A term with $1/\Vpar$ enters with the weight $1/|\Vpar|$, which is the weight of the time spent at a given $\vartheta$.

At fixed $\pphi$ the electron is at $\psi=\psi_s+\pphi+\sigma I|\Vpar|/\omega_{ce}$ [Eq.~\eqref{eq:pphi}]. To first order in this displacement
\begin{equation}
\frac{\partial\Phi_0}{\partial\vartheta}\Big|_{p_\varphi,\xi}=\frac{\partial\Phi_0}{\partial\vartheta}\Big|_{\psi,\xi}
+\sigma I\,\frac{\partial}{\partial\vartheta}\Big(\frac{|V_\parallel|}{\omega_{ce}}\frac{\partial\Phi_0}{\partial\psi}\Big) ,\label{eq:tr-phi0}
\end{equation}
with the right-hand side taken at $\psi=\psi_s+\pphi$. With $\Vpar=\sigma|\Vpar|$, Eq.~\eqref{eq:resp-p} reads
\begin{align}
&\frac1q\frac{dg_e^{\rm lyr}}{d\vartheta}
-\frac{eZ_e}{m_eqV}\frac{\partial\Phi_0}{\partial\vartheta}\Big|_{\psi,\xi}\Big(\partial_V-\frac{2\lambda}{V}\partial_\lambda\Big)g_e^{\rm lyr}\notag\\
&+\sigma\Big\{\frac1q\Big[-I\frac{\partial}{\partial\psi}\Big(\frac{|V_\parallel|}{\omega_{ce}}\Big)+\frac{I}{|V_\parallel|B_0}\frac{\partial\Phi_0}{\partial\psi}\Big]\frac{\partial g_e^{\rm lyr}}{\partial\vartheta}\Big|_{p_\varphi,\xi}\notag\\
&\quad+\frac{R^2B_0}{I|V_\parallel|}\frac{\partial\Phi_0}{\partial\xi}\,\frac{\partial g_e^{\rm lyr}}{\partial p_\varphi}\notag\\
&\quad+\Big[\frac{q_s'}{q}\frac{I|V_\parallel|}{\omega_{ce}}+\frac{R^2B_0^2}{I}\frac{\partial}{\partial\psi}\Big(\frac{|V_\parallel|}{\omega_{ce}}\Big)\notag\\
&\qquad+\frac{R^2B_\vartheta^2}{I}\vartheta'\frac{\partial}{\partial\vartheta}\Big(\frac{|V_\parallel|}{\omega_{ce}}\Big)-\frac{R^2B_0}{I|V_\parallel|}\frac{\partial\Phi_0}{\partial\psi}\Big]\frac{\partial g_e^{\rm lyr}}{\partial\xi}\notag\\
&\quad-\frac{eZ_e}{m_eqV}\,I\frac{\partial}{\partial\vartheta}\Big(\frac{|V_\parallel|}{\omega_{ce}}\frac{\partial\Phi_0}{\partial\psi}\Big)\Big(\partial_V-\frac{2\lambda}{V}\partial_\lambda\Big)g_e^{\rm lyr}\Big\}\notag\\
&=\sigma\frac{R^2B_0}{I|V_\parallel|}C_e\big(g_e^{\rm lyr}\big)-(\text{source }\eqref{eq:source}) .\label{eq:tr-two}
\end{align}
The first line does not contain $\sigma$. It is the derivative~\eqref{eq:tr-line} along the field line of the island and the change of the energy in $\Phi_0$ along it. The curly bracket contains the drifts. Its second square bracket is $\omega_D-\omega_{E,\xi}+\tilde k_e$ with $|\Vpar|$ in place of $\Vpar$, and its last term comes from the second term of~\eqref{eq:tr-phi0}.

The source~\eqref{eq:source} is sorted in the same way. Its part without $\Vpar$ is
\begin{align}
&\frac{R^2}{I}(\mathbf B_2\cdot\nabla S)\,\frac{\partial g_e^{(0,0)}}{\partial S}
-\frac{eZ_e}{m_eqV}\Big[\frac{d\Phi^{\rm lyr}}{d\vartheta}\notag\\
&\quad+\frac{qR^2}{I}(\mathbf B_2\cdot\nabla\Phi_0)\Big]\Big(\partial_V-\frac{2\lambda}{V}\partial_\lambda\Big)g_e^{(0,0)} ,\label{eq:tr-src}
\end{align}
where $d\Phi^\lyr/d\vartheta$ is the derivative of $\Phi^\lyr$ along the field line of the island, as in~\eqref{eq:tr-line}. The other terms of the source contain $\Vpar$ and change sign with $\sigma$. They are the second line of~\eqref{eq:source}, which is the electric drift in $\Phi^\lyr$, and the terms of $\mathcal W_e^\lyr$ with $\Vpar/\omega_{ce}$ in~\eqref{eq:Wlyr}, which are the work of the magnetic drift in $\Phi^\lyr$.

\paragraph{First term.} We integrate by parts:
\begin{align}
&\frac1{4\pi q}\sum_\sigma\sigma\int_{-\vartheta_b}^{\vartheta_b}e^{ik\chi}\frac{dg_e^{\rm lyr}}{d\vartheta}\,d\vartheta
=\frac1{4\pi q}\sum_\sigma\sigma\Big[e^{ik\chi}g_e^{\rm lyr}\Big]_{-\vartheta_b}^{\vartheta_b}\notag\\
&\qquad-\frac{ik}{4\pi q}\sum_\sigma\sigma\int_{-\vartheta_b}^{\vartheta_b}\frac{d\chi}{d\vartheta}\,e^{ik\chi}g_e^{\rm lyr}\,d\vartheta .\label{eq:tr-parts}
\end{align}
At $\vartheta_b$ both phases equal $\pi$, at $-\vartheta_b$ they equal $0$ and $2\pi$, and the responses for the two signs coincide at the bounce points. The boundary terms cancel. With $d\chi/d\vartheta$ given after~\eqref{eq:tr-phase}, the last term is $-(ik/2q)\,\bar g_k^{\,\rm b}$ by the definition~\eqref{eq:tr-harm}. This is Eq.~\eqref{eq:tr-stream}.

\paragraph{Bounce-harmonics $k\neq0$.} For a term that doesn't depend on $\sigma$ it is true that $\sum_\sigma\sigma e^{ik\chi}=e^{ik\chi_+}-e^{-ik\chi_+}=2i\sin(k\chi_+)$. To leading order (see terms that were omitted section) the first term of~\eqref{eq:tr-row} is balanced by the terms that do not contain $\sigma$: the velocity term of the first line of~\eqref{eq:tr-two} and the part~\eqref{eq:tr-src} of the source. All other terms of \eqref{eq:tr-two} and source \eqref{eq:source} are small as $O(\frac{\rho_{\theta e}}{R})$ or $O(\frac{x\rho_{\theta e}}{\sigma_{\Omega}})$. The $k$-component then reads
\begin{align}
&-\frac{ik}{2q}\,\bar g_k^{\,\rm b}-\frac{eZ_e}{m_eqV}\Big\langle e^{ik\chi}\frac{\partial\Phi_0}{\partial\vartheta}\Big|_{\psi,\xi}\Big(\partial_V-\frac{2\lambda}{V}\partial_\lambda\Big)g_e^{\rm lyr}\Big\rangle_\vartheta^{p_\varphi}\notag\\
&=-\frac{i}{2\pi}\int_{-\vartheta_b}^{\vartheta_b}\sin(k\chi_+)\,(\text{terms }\eqref{eq:tr-src})\,d\vartheta .\label{eq:tr-rows0}
\end{align}
The response stands in the velocity term with all its harmonics. We substitute the expansion~\eqref{eq:tr-harm}:
\begin{align}
&-\frac{ik}{2q}\,\bar g_k^{\,\rm b}-\frac{eZ_e}{m_eqV}\sum_{k'}\Big\langle e^{ik\chi}\frac{\partial\Phi_0}{\partial\vartheta}\Big|_{\psi,\xi}\notag\\
&\qquad\times\Big(\partial_V-\frac{2\lambda}{V}\partial_\lambda\Big)\big(\bar g_{k'}^{\,\rm b}e^{-ik'\chi}\big)\Big\rangle_\vartheta^{p_\varphi}\notag\\
&=-\frac{i}{2\pi}\int_{-\vartheta_b}^{\vartheta_b}\sin(k\chi_+)\,(\text{terms }\eqref{eq:tr-src})\,d\vartheta .\label{eq:tr-coupled}
\end{align}
The velocity term couples the one $k$ to all harmonics $k'$. The derivative with respect to $\lambda$ acts on the amplitude and on the phase $\chi$, which depends on $\lambda$.

In the term $k'=0$ the amplitude $\bar g_0^{\,\rm b}$ does not depend on $\vartheta$ and is taken out of the average. The remaining average is integrated by parts. The boundary terms vanish because $\sin(k\chi_+)=0$ at both bounce points, and with $d\chi/d\vartheta$ given after~\eqref{eq:tr-phase}
\begin{align}
\Big\langle e^{ik\chi}\frac{\partial\Phi_0}{\partial\vartheta}\Big|_{\psi,\xi}\Big\rangle_\vartheta^{p_\varphi}
={}&-\frac{ik}{2}\,\Big\langle\frac{R^2B_0}{IV_\parallel}\,e^{ik\chi}\Phi_0\Big\rangle_\vartheta^{p_\varphi}\notag\\
&\Big/\Big\langle\frac{R^2B_0}{IV_\parallel}\Big\rangle_\vartheta^{p_\varphi} .\label{eq:tr-byparts}
\end{align}
Here $\Phi_0$ is taken at fixed $\psi$ and $\xi$, which is the leading order in $q_s'w\vartheta_b$, as in part~(a) below. The terms with $k'\neq0$ are of the relative order~(iv) below and are dropped: they only correct the amplitudes with $k\neq0$, which follow from Eq.~\eqref{eq:tr-coupled} already without them. The amplitude $\bar g_0^{\,\rm b}$ is determined by the equation for $k=0$, Eq.~\eqref{eq:tr-main}, and need not be small compared with the others, so the term $k'=0$ is kept.

Equation~\eqref{eq:tr-coupled} then gives $\bar g_k^{\,\rm b}$ as the sum of two contributions. The first is driven by the source,
\begin{equation}
\frac{q}{\pi k}\int_{-\vartheta_b}^{\vartheta_b}\sin(k\chi_+)\,(\text{terms }\eqref{eq:tr-src})\,d\vartheta,\qquad k\neq0 .\label{eq:tr-srcpart}
\end{equation}
With the first term of~\eqref{eq:tr-src} it is Eq.~\eqref{eq:tr-side}. The second is driven by the harmonic $k=0$,
\begin{align}
&\frac{eZ_e}{m_eV}\,
\Big\langle\frac{R^2B_0}{IV_\parallel}\,e^{ik\chi}\Phi_0\Big\rangle_\vartheta^{p_\varphi}\Big/
\Big\langle\frac{R^2B_0}{IV_\parallel}\Big\rangle_\vartheta^{p_\varphi}\notag\\
&\times\Big(\partial_V-\frac{2\lambda}{V}\partial_\lambda\Big)\bar g_0^{\,\rm b},\qquad k\neq0 ,\label{eq:tr-energy}
\end{align}
which is the analogue of Eq.~\eqref{eq:pe-energy}: an electron keeps $m_eV^2/2+eZ_e\Phi_0$ along the orbit, so that its $V$ changes with $\vartheta$.

Both contributions are even in $k$. Their sum gives the Fourier coefficients of one function of the position on the line, the same for the two signs:
\begin{align}
&g_e^{\rm lyr}(\vartheta)-g_e^{\rm lyr}(-\vartheta_b)\notag\\
&\approx-\int_{-\vartheta_b}^{\vartheta}\frac{qR^2}{I}(\mathbf B_2\cdot\nabla S)\,\frac{\partial g_e^{(0,0)}}{\partial S}\,d\vartheta'\notag\\
&+\frac{eZ_e}{m_eV}\Big[\Phi^{\rm lyr}(\vartheta)-\Phi^{\rm lyr}(-\vartheta_b)\notag\\
&\qquad+\int_{-\vartheta_b}^{\vartheta}\frac{qR^2}{I}(\mathbf B_2\cdot\nabla\Phi_0)\,d\vartheta'\Big]\Big(\partial_V-\frac{2\lambda}{V}\partial_\lambda\Big)g_e^{(0,0)}\notag\\
&+\frac{eZ_e}{m_eV}\big[\Phi_0(\vartheta)-\Phi_0(-\vartheta_b)\big]\Big(\partial_V-\frac{2\lambda}{V}\partial_\lambda\Big)\bar g_0^{\,\rm b} .\label{eq:tr-endpoint}
\end{align}
This function satisfies the first line of~\eqref{eq:tr-two} with $\bar g_0^{\,\rm b}$ in the velocity term and with the terms~\eqref{eq:tr-src}, taken with the opposite sign, on the right-hand side. The integrals and the difference of $\Phi^\lyr$ are taken along the line~\eqref{eq:tr-line}, and the difference of $\Phi_0$ at fixed $\psi$ and $\xi$. The first term is Eq.~\eqref{eq:tr-local}. The second is the change of the energy in the layer potential along the line and in $\Phi_0$ along the line displaced by the layer field. The third is the part~\eqref{eq:tr-energy}.

The harmonic $k=0$ drives the $k\neq0$ through the oscillating parts of the drift coefficients as well; this part is of the relative size of the ratios~(i) and~(ii) below. The part of the source that changes sign with $\sigma$ is considered in~(v).

\paragraph{Bounce-harmonic $k=0$.} We write $g_e^\lyr=\bar g_0^{\,\rm b}+(g_e^\lyr-\bar g_0^{\,\rm b})$. The first part is the same for the two signs and constant along the line.

(a)~Drifts. By the second sum of~\eqref{eq:tr-sign} the second square bracket of the curly bracket of~\eqref{eq:tr-two} and the coefficient of $\partial/\partial\pphi$ average to $\omega_D-\omega_{E,\xi}$ and $\omega_{E,r}$ of Eq.~\eqref{eq:D221}. At a point $\vartheta$ of the line, $\xi$ and $\pphi/w$ differ from their values at $\vartheta=0$ by amounts of order $q_s'w\vartheta$. We take the derivatives of $\bar g_0^{\,\rm b}$ with respect to the values at $\vartheta=0$ out of the average, which is the leading order in $q_s'w\vartheta_b$. The first-order corrections are odd in $\vartheta$, and they vanish if $B_0$ and $\Phi_0$ are even in $\vartheta$ at fixed $\psi$ and $\xi$. For barely trapped electrons in the widest island $q_s'w\vartheta_b$ approaches unity, and the products have to be averaged along the line. The first square bracket of the curly bracket multiplies $\partial_\vartheta\bar g_0^{\,\rm b}|_{\pphi,\xi}=-(d\pphi/d\vartheta)\,\partial_{\pphi}\bar g_0^{\,\rm b}-(d\xi/d\vartheta)\,\partial_\xi\bar g_0^{\,\rm b}$. This term is smaller than the terms kept by the factor $(q-q_s)/q\sim\Delta$ and is dropped.

(b)~Velocity term. Its part in the first line of~\eqref{eq:tr-two} is the same for the two signs and drops out of the first sum of~\eqref{eq:tr-sign}. Its part in the curly bracket is the derivative with respect to $\vartheta$ of $(|\Vpar|/\omega_{ce})\,\partial_\psi\Phi_0$, which is zero at the bounce points. These are the endpoint differences of Appendix~\ref{app:island}.

(c)~Collisions. Multiplied by $R^2B_0/(I\Vpar)$, the scattering term of~\eqref{eq:coll-op} has the factor $2\sigma(\nu_{ee}+\nu_{ei})R^2/(IV)$, and the two signs add up. The derivative with respect to $\lambda$ is taken out of the integral over $\vartheta$: the limits $\pm\vartheta_b$ depend on $\lambda$, but the integrand vanishes there. In~\eqref{eq:coll-op} the derivatives with respect to $\lambda$ are taken at fixed position. The change of $\pphi$ in a collision is of order $\sqrt{2\varepsilon}\,\rho_{\vartheta e}$ in and it is odd in $\sigma$, so it enters the average in the second order and is dropped. The momentum conservation term has the factor $(R^2B_0/I)\,f_e^M/V_{Te}^2$ without $\sigma$ and drops out.

(d)~Source. The part~\eqref{eq:tr-src} drops out for a zero banana width. In the electric drift term $(A/w)\,\partial_Sg_e^{(0,0)}=\partial_{\pphi}g_e^{(0,0)}$ and $(\partial S/\partial\xi)\,\partial_Sg_e^{(0,0)}=\partial_\xi g_e^{(0,0)}$, which gives the first two terms on the right of~\eqref{eq:tr-main}.

The remaining terms of the $k=0$ component, written on the right-hand side, are
\begin{align}
&\Big\langle\frac{R^2B_0}{IV_\parallel}C_e\big(g_e^{\rm lyr}-\bar g_0^{\,\rm b}\big)\Big\rangle_\vartheta^{p_\varphi}
-\frac1{2\pi}\int_{-\vartheta_b}^{\vartheta_b}\{\dots\}\big(g_e^{\rm lyr}-\bar g_0^{\,\rm b}\big)\,d\vartheta\notag\\
&-\frac1{4\pi}\int_{-\vartheta_b}^{\vartheta_b}\Big[\frac{R^2}{I}(\mathbf B_2\cdot\nabla S)\Big]_{\sigma=-1}^{\sigma=+1}\frac{\partial g_e^{(0,0)}}{\partial S}\,d\vartheta\notag\\
&+\frac{eZ_e}{m_eqV}\big\langle\mathcal W_e^{\rm lyr}\big\rangle_\vartheta^{p_\varphi}\Big(\partial_V-\frac{2\lambda}{V}\partial_\lambda\Big)g_e^{(0,0)} .\label{eq:tr-rest}
\end{align}
Here $\{\dots\}$ is the curly bracket of~\eqref{eq:tr-two}, and $g_e^\lyr-\bar g_0^{\,\rm b}$ is the first two terms of~\eqref{eq:tr-endpoint} without their bounce average. The second line is the difference of the magnetic source at the positions of the two signs, $\psi=\psi_s+\pphi\pm I|\Vpar|/\omega_{ce}$. In the last line only the terms of $\mathcal W_e^\lyr$ with $\Vpar/\omega_{ce}$ contribute. Relative to the electric drift term of~\eqref{eq:tr-main} it is of order $L/R$, where $L$ is the characteristic gradient length of the background.

\paragraph{Terms that were omitted.} For the $k\neq0$ components each term is compared with the first term of~\eqref{eq:tr-row}, whose coefficient is $k/(2q)$. For thermal trapped electrons $|\Vpar|/V_{Te}\sim\sqrt\varepsilon$. As in Appendix~\ref{app:checks}, the fast phase gives $\partial_\xi\to i\ell_i$ with $\ell_iq_s'wx=N_i$, the derivative across the contours is $4x/(w\sigma_\Omega)$, and $e\Phi_0/T_e\sim\Delta$.

(i)~Drift along $\xi$. The magnetic part of the second square bracket of~\eqref{eq:tr-two} is of order $(q_s'w/q)\,\rhoth{e}\sqrt\varepsilon$. Multiplied by $\ell_i$ and divided by $1/(2q)$, this is $N_i\sqrt\varepsilon\,\rhoth{e}/x$. The electric part is $(R^2B_0/I|\Vpar|)\,\partial_\psi\Phi_0\sim\rhoth{e}\,e\Phi_0/(2\sqrt\varepsilon\,T_e)$ in the normalisation~\eqref{eq:D231}, which gives $N_i\rhoth{e}/(sx\sqrt\varepsilon)$. The first square bracket of the curly bracket is smaller: it changes the coefficient of the derivative along the line by the relative amount $\rhoth{e}\,e\Phi_0/(2\sqrt\varepsilon\,T_e)$, without the factor $\ell_i$.

(ii)~Banana width. At fixed $\pphi$ the electron is displaced from $\psi_s+\pphi$ by $\pm I|\Vpar|/\omega_{ce}$, at most $\sqrt{2\varepsilon}\,\rhoth{e}w$ at the thermal speed. In units of the half-width of the layer, $w\sigma_\Omega/(4x)$, this is $4x\sqrt{2\varepsilon}\,\rhoth{e}/\sigma_\Omega$. The source at the positions of the two signs differs by this relative amount, and so does the response. The radial electric drift, the term with $\partial/\partial\pphi$ in~\eqref{eq:tr-two}, is of the relative size of this ratio multiplied by $\sqrt2\,nq\,e\Phi_0/(2\varepsilon T_e)$.

(iii)~Collisions. The range of $\Vpar/V$ for trapped electrons is of order $\sqrt\varepsilon$, so the scattering out of the trapped range has the rate $(\nu_{ee}+\nu_{ei})/\varepsilon$. Relative to the first term the collision term is $(\nu_{ee}+\nu_{ei})/(\varepsilon k\omega_b)$, where $\omega_b=[2q\langle R^2B_0/I\Vpar\rangle_\vartheta^{\pphi}]^{-1}$ is the bounce frequency.

(iv)~Velocity term. The response changes over the trapped range of $\lambda$, whose width is of order $2\varepsilon/B_0$, so that $(2\lambda/V)\,\partial_\lambda\sim1/(\varepsilon V)$. With $\partial_\vartheta\Phi_0\sim\Phi_0$ and $m_eV_{Te}^2=2T_e$ the velocity term is of relative order $e\Phi_0/(2\varepsilon T_e)$. It compares the change of $e\Phi_0$ along the orbit with the parallel energy of a trapped electron, of order $\varepsilon T_e$.

(v)~Electric drift in $\Phi^\lyr$. The second line of the source~\eqref{eq:source} contains $1/\Vpar$. By the second sum of~\eqref{eq:tr-sign} it enters the $k$ component through $\cos(k\chi_+)$ with the weight $1/|\Vpar|$. Its bounce average is in the  $k=0$ component, on the right-hand side of Eq.~\eqref{eq:tr-main}. For $k\neq0$ it adds to $\bar g_k^{\,\rm b}$ the contribution
\begin{align}
&-\frac{iq}{\pi k}\int_{-\vartheta_b}^{\vartheta_b}\cos(k\chi_+)\,\frac{R^2B_0}{I|V_\parallel|}\Big[\frac{A}{w}\frac{\partial\Phi^{\rm lyr}}{\partial\xi}\Big|_{\psi,\vartheta}\notag\\
&-\frac{\partial S}{\partial\xi}\frac{\partial\Phi^{\rm lyr}}{\partial\psi}\Big|_{\xi,\vartheta}\Big]d\vartheta\;\frac{\partial g_e^{(0,0)}}{\partial S},\qquad k\neq0 .\label{eq:tr-edrift}
\end{align}
This contribution is odd in $k$ and is not contained in~\eqref{eq:tr-endpoint}. It has opposite signs for $\sigma=\pm1$ and cancels in the sum of the two signs [first line of~\eqref{eq:tr-legs}]: the electric drift moves the electron across the contours in the same direction on the way forth and on the way back, and only the change of this drift along the field line within one bounce enters. At the resonance the phase of $\Phi^\lyr$ is stationary along the line, and this change is small.
\bibliography{references}

\end{document}